\pdfoutput=1
\documentclass[letterpaper,twocolumn,10pt]{article}
\PassOptionsToPackage{table}{xcolor}
\usepackage{usenix}

\usepackage{amsmath, amssymb, amsthm}
\usepackage{pifont}

\usepackage{graphicx}
\usepackage{tikz}
\usetikzlibrary{arrows.meta, positioning, calc, shapes.misc, backgrounds}
\usepackage[font=footnotesize]{subfig}

\usepackage{booktabs}
\usepackage{multirow}
\usepackage{tabularx}
\usepackage{nicematrix}
\usepackage[most]{tcolorbox}
\usepackage{enumitem}

\definecolor{headerblue}{RGB}{45, 62, 80}
\definecolor{tableheadcolor}{RGB}{210, 226, 242}
\definecolor{rowgray}{RGB}{245, 245, 245}
\definecolor{ourwork}{RGB}{235, 245, 235}

\definecolor{poscolor}{rgb}{0.0, 0.45, 0.75}
\definecolor{negcolor}{rgb}{0.75, 0.0, 0.0}

\newcommand{\cmark}{\ding{51}}
\newcommand{\xmark}{\ding{55}}

\newtheorem{theorem}{Theorem}

\begin{document}

\date{}
\title{\Large \bf Efficient One-Way Private Set Union Secure Against Malicious Senders from Symmetric-Key Techniques}
\author{
{\rm Guowei Ling}$^{1}$, {\rm Peng Tang}$^{1,}$\thanks{Corresponding author.}\hspace{0.4em}, {\rm Jingwei Hu}$^{2}$, {\rm Xiangfu Song}$^{3}$, {\rm Haiyang Xue}$^{4}$, {\rm Weidong Qiu}$^{1}$\\[0.4em]
\normalsize $^{1}$Shanghai Jiao Tong University \quad $^{2}$Beijing Institute of Technology\\
\normalsize $^{3}$Nanyang Technological University \quad $^{4}$Singapore Management University\\[0.3em]
\small\texttt{\{gw\_ling, tangpeng, qiuwd\}@sjtu.edu.cn}, \texttt{davidhoo471494221@gmail.com},\\
\small\texttt{bintasong@gmail.com}, \texttt{haiyangxue@smu.edu.sg}
}

\maketitle

\begin{abstract}
Private set union (PSU) enables two parties to compute the union of their private sets without revealing the intersection.
Securing PSU against a malicious sender in the standard one-way setting remains notoriously challenging.
Existing constructions rely heavily on expensive public-key operations to extract the sender's effective input and enforce consistency across protocol phases, creating substantial performance bottlenecks.
In this paper, we present the first linear ($O(n)$) one-way PSU protocol secure against a malicious sender that relies exclusively on symmetric-key techniques beyond base oblivious transfers.
Instead of enforcing input consistency through heavyweight proofs, our design couples the sender's state across protocol phases.
Specifically, we combine an oblivious pseudorandom function (OPRF) with a new enhanced multi-query reverse private membership test (EMQRPMT).
Integrating a secret-shared OPRF and an oblivious key-value store further eliminates cuckoo hashing while ensuring that any accepted cross-phase inconsistency either leaves the union unchanged or requires guessing a hidden PRF value.
To instantiate the underlying equality checks, we introduce indexed OPRF equality to bind each open-output comparison to its transfer coordinate, alongside a direct authenticated GMW equality protocol for the secret-shared variant that prevents leakage during execution.
In a LAN setting, our primary malicious-sender protocol and its semi-honest counterpart achieve $4.5\times$--$12.2\times$ and $8.7\times$--$11.5\times$ speedups over prior protocols, respectively.
Over 200~Mbps and 100~Mbps WAN links, the primary protocol still achieves speedups of up to $4.7\times$ and $3.1\times$.
\end{abstract}

\section{Introduction}

In a private set union (PSU) protocol, a sender and a receiver each hold a private set and jointly compute their union, while the elements in the intersection remain hidden from both parties. Most works consider the one-way PSU setting, in which only the receiver obtains the output. PSU has been used in a wide range of works to support privacy-preserving computation across various applications, such as cyber risk assessment~\cite{lv04,hlss16}, privacy-preserving data aggregation~\cite{bsm10}, and private identity matching~\cite{gmr21}.

Early PSU protocols~\cite{ks05,f07,hn12,dc17} relied heavily on expensive public-key techniques, resulting in high computational overhead. A major performance breakthrough did not emerge until Kolesnikov et al.~\cite{krtw19} proposed the first PSU protocol based on symmetric-key techniques. Therefore, designing PSU protocols based on symmetric-key techniques is highly beneficial for their practical efficiency.

However, over the past several years, all PSU protocols based on symmetric-key techniques~\cite{gmr21,jsz22,jszg24,cssw25} have been developed only in the semi-honest model. The only works that consider malicious security~\cite{hn12,ghll22,pgt26} all rely on expensive public-key operations, such as zero-knowledge proofs and homomorphic encryption. This also indirectly reflects how challenging it is to achieve malicious security in PSU using only symmetric-key techniques, as no such protocol has emerged in more than a decade.

Beyond the technical challenges, the ideal functionality of the PSU itself becomes rather subtle in the malicious setting. Since only the receiver obtains the union, a malicious receiver can trivially extract the sender's entire private set by inputting random dummy elements. This inherent feature of the ideal functionality makes security against a malicious receiver in the one-way setting theoretically of limited practical significance~\cite{hn12,ghll22,pgt26}. Therefore, in the one-way setting, malicious security for PSU is primarily concerned with a malicious sender.

Moreover, we observe that even in the semi-honest setting, PSU protocols based on symmetric-key techniques~\cite{krtw19,gmr21,jsz22,jszg24,cssw25} do not achieve linear complexity. Therefore, a theoretically significant open question still remains in the study of PSU:
{\itshape Can one construct a PSU protocol in the standard one-way setting that achieves security against a malicious sender, relies solely on symmetric-key techniques apart from base oblivious transfers (OTs), and attains linear complexity?}

We answer the above question in the affirmative. Achieving malicious security hinges on input extraction in the ideal/real simulation paradigm. In the absence of zero-knowledge proofs, input extraction becomes highly challenging. Since a PSU protocol consists of multiple phases, a malicious sender can easily use inconsistent inputs across different phases of the execution. For example, it may use one set of elements in the early membership-testing phase, but later provide tampered messages or permute the input order in a subsequent phase. Such attacks, which violate cross-phase input consistency, prevent the simulator from accurately extracting the sender's effective input and thus cause the security proof to break down. Although many of the underlying submodules, such as oblivious pseudorandom function (OPRF) and OT, now admit maliciously secure instantiations, Pu et al.~\cite{pgt26} pointed out that these modules need to be bound together, and how to achieve such binding remains unknown. As a result, existing works have had to fall back on expensive public-key techniques to enforce protocol-state consistency.

\subsection{Our Contributions}

In summary, we make the following main contributions.

\begin{itemize}[leftmargin=*, itemindent=0em,itemsep=0.0em]
\item \noindent \textbf{Theoretical breakthrough.}
We present the first linear ($O(n)$) one-way PSU protocol secure against a malicious sender that relies exclusively on symmetric-key techniques beyond base OTs, with its complexity and security advantages over prior protocols summarized in Table~\ref{theoretical-comparison}.
At the core of our construction, EMQRPMT eliminates the reliance on cuckoo hashing~\cite{cuckoo04} in prior symmetric-key PSU protocols~\cite{gmr21,jsz22,jszg24,cssw25}, serving as the key enabler for linear computation and communication complexity.
Complementing this, our indexed EQ protocol completes the open-output state binding by tightly tying every comparison input to its global transfer coordinate.
Beyond PSU, EMQRPMT naturally extends to other primitives, as detailed in Appendix~\ref{secpso}, and is of independent interest.

\item \noindent \textbf{Model completeness.}
To address during-execution leakage~\cite{jszg24,pgt26} while preserving the standard one-way PSU functionality, we design two malicious-sender protocol variants in Figures~\ref{malpsu} and~\ref{malpsu1}, including an enhanced variant that completely prevents such leakage via secret-shared state.
We further provide a semi-honest variant of our construction in Figure~\ref{semipsu}.

\item \noindent \textbf{Excellent practical performance.}
We implement our protocols and conduct extensive evaluations across LAN and WAN settings, comparing our malicious-sender protocols against the state-of-the-art one-way construction~\cite{pgt26} and our semi-honest variant against state-of-the-art semi-honest baselines~\cite{jszg24,cssw25,tbz25}.
In a LAN setting, our primary malicious-sender protocol in Figure~\ref{malpsu} achieves a substantial $4.5\times$--$12.2\times$ speedup over~\cite{pgt26} (EUROCRYPT~2026), while our semi-honest variant achieves an $8.7\times$--$11.5\times$ speedup over~\cite{tbz25} (USENIX Security~2025).
In the 200~Mbps and 100~Mbps WAN settings, the primary protocol still achieves significant speedups of up to $4.7\times$ and $3.1\times$, respectively.
\end{itemize}

\begin{table}[!t]
\centering
\caption{Comparison of complexity and security features of PSU protocols. Here, Comm., Comp., and PK denote communication, computation, and public-key, respectively.}
\label{theoretical-comparison}
\setlength{\tabcolsep}{4pt}
\resizebox{\columnwidth}{!}{
\begin{NiceTabular}{l ccccc}[
  code-before = {
    \rowcolor{headerblue}{1}
    \rowcolors{2}{white}{rowgray}
    \rowcolor{ourwork}{12}
  }
]
\toprule
\textcolor{white}{\textbf{Protocol}} &
\textcolor{white}{\textbf{Comm.}} &
\textcolor{white}{\textbf{Comp.}} &
\Block{}{\textcolor{white}{\textbf{No Exec.}}\\\textcolor{white}{\textbf{Leakage}}} &
\Block{}{\textcolor{white}{\textbf{Malicious}}\\\textcolor{white}{\textbf{Sender}}} &
\Block{}{\textcolor{white}{\textbf{No PK}}\\\textcolor{white}{\textbf{Ops.}}} \\
\midrule
KRTW19 \cite{krtw19}   & $O(n \log n)$ & $O(n \log n \log \log n)$ & \xmark & \xmark & \cmark \\
GMR$^+$21 \cite{gmr21} & $O(n \log n)$ & $O(n \log n)$             & \xmark & \xmark & \cmark \\
JSZ$^+$22 \cite{jsz22} & $O(n \log n)$ & $O(n \log n)$             & \xmark & \xmark & \cmark \\
GHLL22 \cite{ghll22}   & $O(n)$        & $O(n \log \log n)$        & \xmark & \cmark & \xmark \\
ZCL$^+$23 \cite{zcl23} & $O(n)$        & $O(n)$                    & \xmark & \xmark & \xmark \\
CZZ$^+$24 \cite{czz24} & $O(n)$        & $O(n)$                    & \xmark & \xmark & \xmark \\
JSZG24 \cite{jszg24}   & $O(n \log n)$ & $O(n \log n)$             & \cmark & \xmark & \cmark \\
CSSW25 \cite{cssw25}   & $O(n \log n)$ & $O(n \log n)$             & \xmark & \xmark & \cmark \\
TBZ$^+$25 \cite{tbz25} & $O(n)$        & $O(n)$                    & \cmark & \xmark & \xmark \\
PGT26 \cite{pgt26}     & $O(n)$        & $O(n)$                    & \cmark & \cmark & \xmark \\
\midrule
\textbf{Ours} & $\mathbf{O(n)}$ & $\mathbf{O(n)}$ & \cmark & \cmark & \cmark \\
\bottomrule
\end{NiceTabular}
}
\end{table}

\section{Technical Overview}
\label{secoverview}

Our goal is to realize a linear-time malicious-sender-secure PSU protocol in the standard one-way setting using only symmetric-key techniques, except for base OTs. This section presents a high-level overview of our construction, the main challenges, and the core intuition behind our design.

We begin with the design of existing mainstream efficient semi-honest PSU protocols and then progressively generalize them to achieve security against the malicious sender. Prior works~\cite{krtw19,gmr21,jsz22,zcl23,czz24,jszg24,cssw25} generally follow the multi-query reverse private membership test (MQRPMT) paradigm for constructing PSU protocols. Let both parties hold sets of size $n$, where the sender holds $X = \{x_i\}_{i\in[n]}$ and the receiver holds $Y$. Concretely, by invoking an MQRPMT protocol, the receiver obtains a bit vector $E = \{e_i\}_{i\in[n]}$, where $e_i = 1$ indicates that $x_i \in Y$. The parties then invoke an OTE protocol~\cite{iknp03,kos15,rrt23}, in which the sender provides $\{(x_i,\bot)\}_{i\in[n]}$ and the receiver provides $\{e_i\}_{i\in[n]}$ as inputs. Let $Z$ be the set consisting of all non-$\bot$ values obtained by the receiver. The receiver then outputs the union $U = Z \cup Y$.

A malicious sender may arbitrarily craft the OT messages, causing the receiver to obtain incorrect items rather than the intended elements in $X \setminus Y$. To handle such adversarial behavior, the simulator must extract the sender's effective input during the simulation. Without this extraction, the simulator cannot consistently program the ideal functionality $\mathcal{F}_{\mathsf{PSU}}$ to produce outputs that match the sender's real-world behavior.

\noindent \textbf{Challenge 1: How to ensure that the sender cannot forge OT messages}. To address this challenge, we examined prior malicious-sender-secure PSU protocols~\cite{hn12,ghll22,pgt26}, which rely on expensive zero-knowledge proofs. Since our goal is to use only symmetric-key operations, a different approach is needed. Fortunately, the malicious private set intersection (PSI) protocol of Liu et al.~\cite{lzq23} provides useful inspiration. Their key idea is to introduce an OPRF protocol that enables the extraction of the parties' effective inputs. 

\begin{figure}[htb]
\centering
\begin{tcolorbox}[
    colback=white,
    colframe=gray!60,
    arc=0mm,
    boxrule=0.5pt,
    left=10pt,
    right=10pt,
    top=8pt,
    bottom=8pt,
    sharp corners,
    width=0.95\linewidth,
    enhanced
]
\textbf{Input}: The sender $\mathcal{P}_1$ holds a private set $X$, and the receiver $\mathcal{P}_2$ holds a private set $Y$.\\
\textbf{Output}: The receiver $\mathcal{P}_2$ outputs the union $X \cup Y$.\\
\textbf{Common}: $\mathcal{F}_{\mathsf{OPRF}}$, $\mathcal{F}_{\mathsf{MQRPMT}}$, and $\mathcal{F}_{\mathsf{OTE}}$.
\begin{enumerate}[leftmargin=*, itemindent=0em,itemsep=0.0em]
    \item $\mathcal{P}_2$ acts as the OPRF sender with key $k^\mathsf{o} \in \{0,1\}^\kappa$, while $\mathcal{P}_1$ acts as the OPRF receiver with input set $X$. They invoke $\mathcal{F}_{\mathsf{OPRF}}$, after which $\mathcal{P}_1$ obtains
    $X^\prime=\{F^\mathsf{o}(k^\mathsf{o},x)\mid x\in X\}$.
    Meanwhile, $\mathcal{P}_2$ locally computes
    $Y^\prime=\{F^\mathsf{o}(k^\mathsf{o},y)\mid y\in Y\}$.

    \item Let $X^\prime=(x_1^\prime,\ldots,x_n^\prime)$. $\mathcal{P}_1$ and $\mathcal{P}_2$ invoke the ideal functionality $\mathcal{F}_{\mathsf{MQRPMT}}$ with inputs $X^\prime$ and $Y^\prime$, respectively. $\mathcal{P}_2$ obtains $E=\{e_i\}_{i\in[n]}$ such that, for each $i$, $e_i=1$ if and only if $x_i^\prime\in Y^\prime$.
    \label{blueprint2}
    \item $\mathcal{P}_1$ inputs the ordered batch $\{(x_i\|x_i^\prime,\bot)\}_{i\in[n]}$, while $\mathcal{P}_2$ inputs $E$, to invoke the ideal functionality $\mathcal{F}_{\mathsf{OTE}}$. Party $\mathcal{P}_2$ ignores $\bot$ or malformed outputs, parses each remaining output as $z_i\|z_i^\prime$, and computes $Z^*=\{z_i \mid F^\mathsf{o}(k^\mathsf{o},z_i)=z_i^\prime \}$.
       \label{blueprint3}

    \item $\mathcal{P}_2$ outputs the union
    $X \cup Y = Y \cup Z^*$.
\end{enumerate}
\end{tcolorbox}
\caption{A toy blueprint for a malicious-sender-secure PSU protocol}
\label{beginpsu}
\end{figure}

Figure~\ref{beginpsu} illustrates an initial high-level blueprint of our PSU protocol. At the outset of the protocol, PSU sender $\mathcal{P}_1$ acts as the OPRF receiver on its input set $X$, while PSU receiver $\mathcal{P}_2$ acts as the OPRF sender with key $k^\mathsf{o}$. Later, when forming the OT messages, $\mathcal{P}_1$ provides tuples of the form $(x_i\|x_i^\prime,\bot)$, where $x_i^\prime=F^\mathsf{o}(k^\mathsf{o},x_i)$. Since $\mathcal{P}_1$ does not know $k^\mathsf{o}$, the probability that it can produce a valid tag for an unqueried item is negligible. This rules out OT-message forgery. Therefore, Challenge~1 can be addressed by introducing only a single additional OPRF protocol. Moreover, driven by the rapid advances in PSI, maliciously secure OPRF protocols~\cite{rs21,rr22,bpsy23} have become remarkably efficient in recent years.

However, realizing a malicious-sender-secure PSU using only symmetric-key techniques turns out to be significantly more challenging than we initially anticipated. Preventing $\mathcal{P}_1$ from forging OTE messages alone is insufficient. It is also necessary to couple the input ordering used in Steps~\ref{blueprint2} and~\ref{blueprint3} of Figure~\ref{beginpsu}, namely, the inputs to MQRPMT and OTE. To illustrate this issue, consider the simple case where $X=\{x_1,x_2\}$. After executing the OPRF protocol, the sender obtains $x_1^\prime=F^\mathsf{o}(k^\mathsf{o},x_1)$ and $x_2^\prime=F^\mathsf{o}(k^\mathsf{o},x_2)$. It can then mount the following attack: it invokes MQRPMT on the ordered inputs $(x_1^\prime,x_2^\prime)$, but later invokes OTE using the reordered messages $((x_2\|x_2^\prime,\bot),(x_1\|x_1^\prime,\bot))$. To see this more concretely, focus on the first position. There are two cases:
\begin{itemize}[leftmargin=*, itemindent=0em,itemsep=0.0em]
  \item If $x_1 \in Y$, then $e_1 = 1$, and the receiver obtains $\bot$ at the first OTE position. Hence, $x_2$ is not output.
  \item If $x_1 \notin Y$, then $e_1 = 0$. Since $(x_2 \| x_2^\prime,\bot)$ is a valid OT input that has merely been reordered, the receiver instead obtains $x_2$. 
\end{itemize}

Therefore, in the real protocol, whether $x_2$ is output depends entirely on the value of $e_1$, which is determined by $x_1$. In other words, $x_2$ is output only if the receiver does not hold $x_1$. This behavior cannot be simulated in the ideal world. Once the simulator extracts an effective set $X_{\mathsf{eff}}$ and submits it to $\mathcal{F}_{\mathsf{PSU}}$, the functionality simply returns $X_{\mathsf{eff}} \cup Y$. If $x_2 \in X_{\mathsf{eff}}$, then $x_2$ is output regardless of whether $x_1 \in Y$. Thus, the real execution induces a conditional output behavior for $x_2$, whereas the ideal functionality can only realize unconditional output, creating an inherent inconsistency. We refer to this as a mix-and-match attack. Note that the mix-and-match attack is not specific to Figure~\ref{beginpsu}. Rather, we observe that it is inherent to PSU protocols that follow the paradigm of first performing membership tests and then executing OT, since a malicious sender can permute the order of its items, thereby breaking the correspondence between the two stages.

\noindent\textbf{Challenge 2: How to prevent the mix-and-match attack}. We propose EMQRPMT, whose interface is given in Figure~\ref{figrpmt}, to replace the original MQRPMT and couple the input ordering used by the membership test to the later OTE messages. Unlike the original MQRPMT, it not only outputs the bits $e_i$ indicating whether $x_i \in Y$\footnote{When presented as a standalone protocol, MQRPMT uses $X$ and $Y$ to denote the parties' inputs.}, but also produces additive shares of a PRF value on each input $x_i$, with the shares distributed to the two parties.

\begin{figure}[htb]
\centering
\begin{tikzpicture}[
    scale=0.86, every node/.style={transform shape},
    node distance=0.8cm and 5.2cm,
    party/.style={draw, thick, fill=white, double, double distance=1.2pt, minimum width=2.2cm, minimum height=0.7cm, font=\sffamily\small\bfseries},
    func/.style={draw, line width=0.8pt, fill=gray!8, chamfered rectangle, inner sep=4pt},
    msg/.style={-{Stealth[inset=0pt, length=5pt, width=4pt]}, line width=0.7pt},
    res/.style={-{Stealth[inset=0pt, length=5pt, width=4pt]}, line width=0.7pt, dashed},
    note/.style={font=\small, black, fill=white, inner sep=1.2pt, align=center},
    stepnum/.style={circle, fill=black, text=white, font=\scriptsize\bfseries, inner sep=1pt, draw=white, line width=1pt}
]

    \node[party] (P1) {$\mathcal{P}_1: X$};
    \node[party, right=5.2cm of P1] (P2) {$\mathcal{P}_2: Y$};

    \begin{scope}
        \fill[gray!6] ($(P1.south)+(0,-0.2)$) rectangle ($(P2.south)+(0,-2.0)$);
        \fill[gray!6] ($(P1.south)+(0,-4.3)$) rectangle ($(P2.south)+(0,-6.5)$);
    \end{scope}
    
    \node[draw, line width=0.8pt, fill=blue!3, below=7.0cm of $(P1)!0.5!(P2)$, text width=6.0cm, align=left, font=\small, inner sep=5pt] (out) {
        \textbf{Local Recovery} (\textit{by} $\mathcal{P}_2$):\\
        \vspace{2pt}
        \quad \textbullet~ Filter: $Z^* = \{z_i \mid (F^\mathsf{o}(k^\mathsf{o},z_i)=z_i^\prime)$\\
        \quad\quad\quad\quad $\text{and } (z_i^{\prime\prime}\oplus \langle F^\mathsf{sso}(k^\mathsf{sso},x^\prime_i)\rangle_2$\\
        \quad\quad\quad\quad $= F^\mathsf{sso}(k^\mathsf{sso},z_i^\prime))\}$\\
        \quad \textbullet~ \textbf{Output:} $Y \cup Z^*$
    };

    \draw[line width=1.1pt, gray!35] (P1.south) -- +(0,-7.8);
    \draw[line width=1.1pt, gray!35] (P2.south) -- +(0,-7.8);

    \node[func, below=0.7cm of $(P1)!0.5!(P2)$] (Foprf) {$\mathcal{F}_{\mathsf{OPRF}}$};
    \node[stepnum, anchor=center] at (Foprf.north west) {1}; 
    
    \draw[msg] ([yshift=-0.4cm]P1.south) -- (Foprf.west) node[pos=0.4, above, note] {$X$};
    \draw[msg] ([yshift=-0.4cm]P2.south) -- (Foprf.east) node[pos=0.4, above, note] {$k^\mathsf{o} \leftarrow \{0,1\}^\kappa$};
    \draw[res] (Foprf.west) -- ([yshift=-1.3cm]P1.south) node[pos=0.5, below, note] {$X' = \{F^\mathsf{o}(k^\mathsf{o}, x)\}$};
    \node[font=\footnotesize, blue!40!black, below=1.7cm of $(P1)!0.5!(P2)$] (Ynote) 
        {$\blacksquare$ \textit{$\mathcal{P}_2$ local computes:} $Y' = \{F^\mathsf{o}(k^\mathsf{o}, y) \mid y \in Y\}$};

    \node[func, below=3.0cm of $(P1)!0.5!(P2)$] (Fmq) {$\Pi_{\mathsf{EMQRPMT}}$};
    \node[stepnum, anchor=center] at (Fmq.north west) {2}; 
    
    \draw[msg] ([yshift=-2.6cm]P1.south) -- (Fmq.west) node[pos=0.4, above, note] {$X'$};
    \draw[msg] ([yshift=-2.6cm]P2.south) -- (Fmq.east) node[pos=0.4, above, note] {$Y', k^\mathsf{sso} \leftarrow \{0,1\}^{4\kappa}$};
    
    \draw[res] (Fmq.west) -- ([yshift=-3.8cm]P1.south) node[pos=0.45, below, note] {$\{\langle F^\mathsf{sso}(k^\mathsf{sso}, x'_i) \rangle_1\}$};
    \draw[res] (Fmq.east) -- ([yshift=-3.8cm]P2.south) node[pos=0.45, below, note] {$E,$\\$\{\langle F^\mathsf{sso}(k^\mathsf{sso}, x'_i) \rangle_2\}$};

    \node[func, below=5.3cm of $(P1)!0.5!(P2)$] (Fote) {$\mathcal{F}_{\mathsf{OTE}}$};
    \node[stepnum, anchor=center] at (Fote.north west) {3}; 
    
    \draw[msg] ([yshift=-4.8cm]P1.south) -- (Fote.west) node[pos=0.35, above, note] {$\{(x_i \| x_i^\prime \| \langle F^\mathsf{sso}(k^\mathsf{sso}, x^\prime_i) \rangle_1, \bot)\}$};
    \draw[msg] ([yshift=-4.8cm]P2.south) -- (Fote.east) node[pos=0.4, above, note] {$E$};
    
    \draw[res] (Fote.east) -- ([yshift=-6.2cm]P2.south) node[pos=0.45, below, note] {$Z = \{z_i\|z_i^\prime\|z_i^{\prime\prime} \}$};

    \draw[msg, darkgray, thin] ([yshift=-7.0cm]P2.south) -- (out.east);

\end{tikzpicture}
\caption{Overview of our PSU protocol secure against a malicious sender.}
\label{psuoverview}
\end{figure}
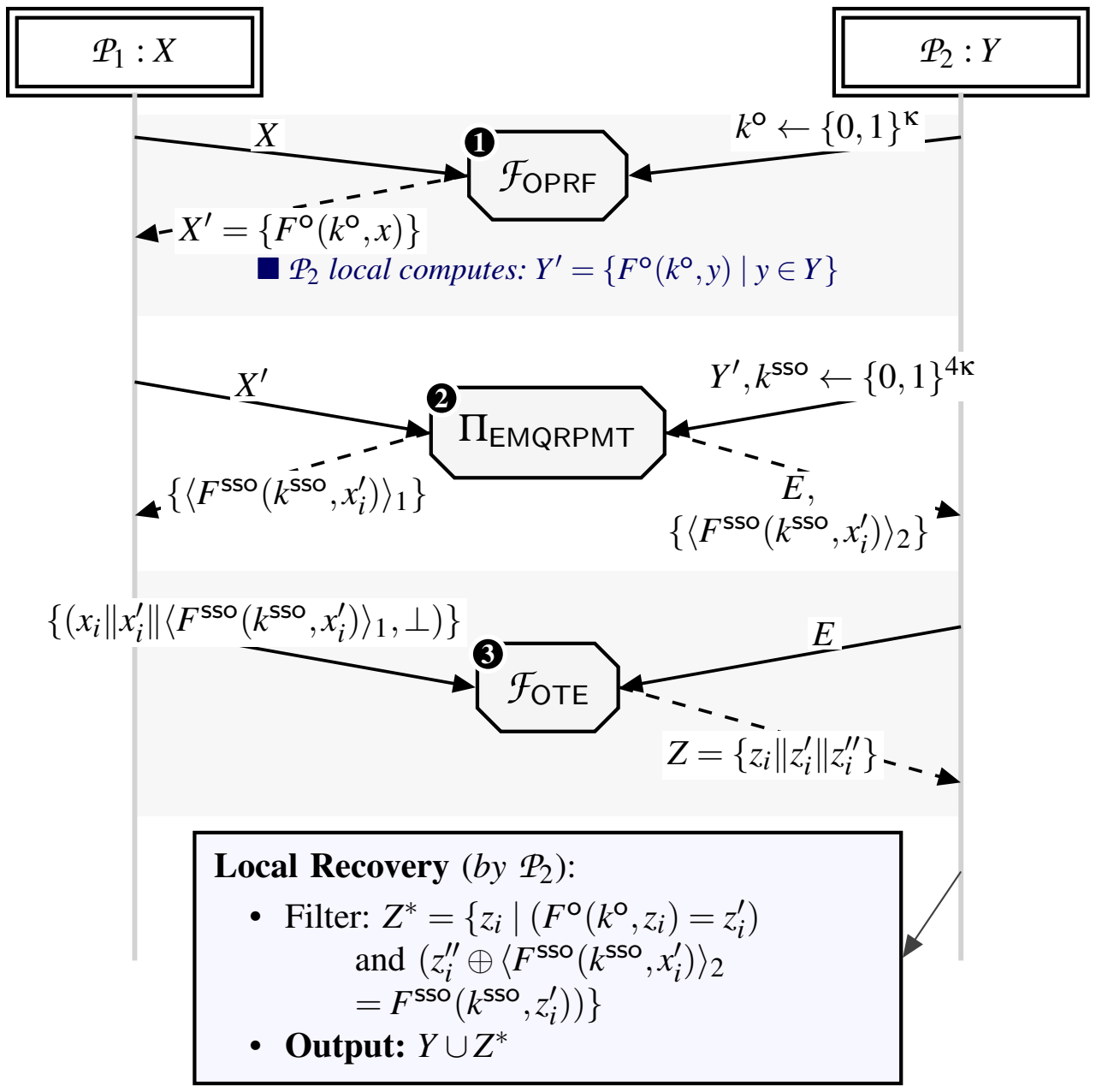

The PSU protocol flow is shown in Figure~\ref{psuoverview}. Specifically, $\mathcal{P}_2$ additionally samples a key $k^\mathsf{sso}$ and runs EMQRPMT with $\mathcal{P}_1$, which holds the ordered vector $X^\prime=(x_1^\prime,\ldots,x_n^\prime)$, where $x_i^\prime=F^\mathsf{o}(k^\mathsf{o},x_i)$. As a result, $\mathcal{P}_1$ obtains $\{\langle F^\mathsf{sso}(k^\mathsf{sso},x_i^\prime)\rangle_1\}_{i\in[n]}$, while $\mathcal{P}_2$ obtains the bit vector $E=(e_1,\ldots,e_n)$ together with $\{\langle F^\mathsf{sso}(k^\mathsf{sso},x_i^\prime)\rangle_2\}_{i\in[n]}$. Subsequently, sender $\mathcal{P}_1$ provides the ordered OTE messages $\{(x_i\|x_i^\prime\|\langle F^\mathsf{sso}(k^\mathsf{sso},x_i^\prime)\rangle_1,\bot)\}_{i\in[n]}$, while $\mathcal{P}_2$ continues to use $E$ as its input to OTE. Receiver $\mathcal{P}_2$ ignores $\bot$ or malformed outputs, parses each remaining output as $z_i\|z_i^\prime\|z_i^{\prime\prime}$, and computes $Z^*=\{z_i\mid F^\mathsf{o}(k^\mathsf{o},z_i)=z_i^\prime\text{ and }z_i^{\prime\prime}\oplus\langle F^\mathsf{sso}(k^\mathsf{sso},x_i^\prime)\rangle_2=F^\mathsf{sso}(k^\mathsf{sso},z_i^\prime)\}$. Finally, $\mathcal{P}_2$ outputs the union $Y\cup Z^*$.

We now explain why this is sufficient to rule out the mix-and-match attack. Consider again a sender that changes the tuple placed at the first OTE position. If the corresponding EMQRPMT query is a nonmember, the relevant PRF value is hidden from the sender. To make a reordered tuple pass the second verification equation, the sender must predict the PRF difference between the original query and the substituted tag, which succeeds only with the bounded guessing probability. Hence, except with negligible probability, every accepted tuple at a nonmember position is consistent with the query fixed at that position. The situation is different at a member position: values exposed through the OKVS may allow the sender to translate its share to another member tag. However, the OPRF check then guarantees that the recovered plaintext is an element of $Y$, so the substitution cannot change the union. Returning to the ideal world, the simulator includes the accepted nonmember tuples in the sender's effective input and may ignore substitutions among member tuples. The resulting set produces exactly the same union as the real execution. Theorem~\ref{proofpsu} uses this observation to extract the sender's input.

A highly subtle but critical issue is how the receiver should handle invalid OTE messages. At first glance, one may expect the receiver to abort whenever a consistency check fails. In our setting, however, this is not viable. A malicious sender can deliberately place a malformed tuple in the first OTE branch to test whether the corresponding item belongs to $Y$. If the item is absent, then $e_i=0$, and the receiver retrieves the malformed tuple and aborts. If the item is present, then $e_i=1$, and the receiver obtains $\bot$ without aborting. Hence, observable abort behavior would itself leak membership information to the sender. Therefore, the receiver must ignore invalid OTE messages, even when it can detect that the sender is cheating. This introduces additional complexity into the simulation. The simulator uses only accepted elements as the sender's effective input, so the number of extracted elements may be smaller than $|X|$. Furthermore, the simulator cannot simply pad the extracted set to fix this mismatch, since it does not know $Y$. This is nevertheless permitted by $\mathcal{F}_{\mathsf{PSU}}$, which accepts a malicious sender input of size at most $n$, and follows the standard treatment in prior works~\cite{rs21,rr22,bpsy23,pgt26}.

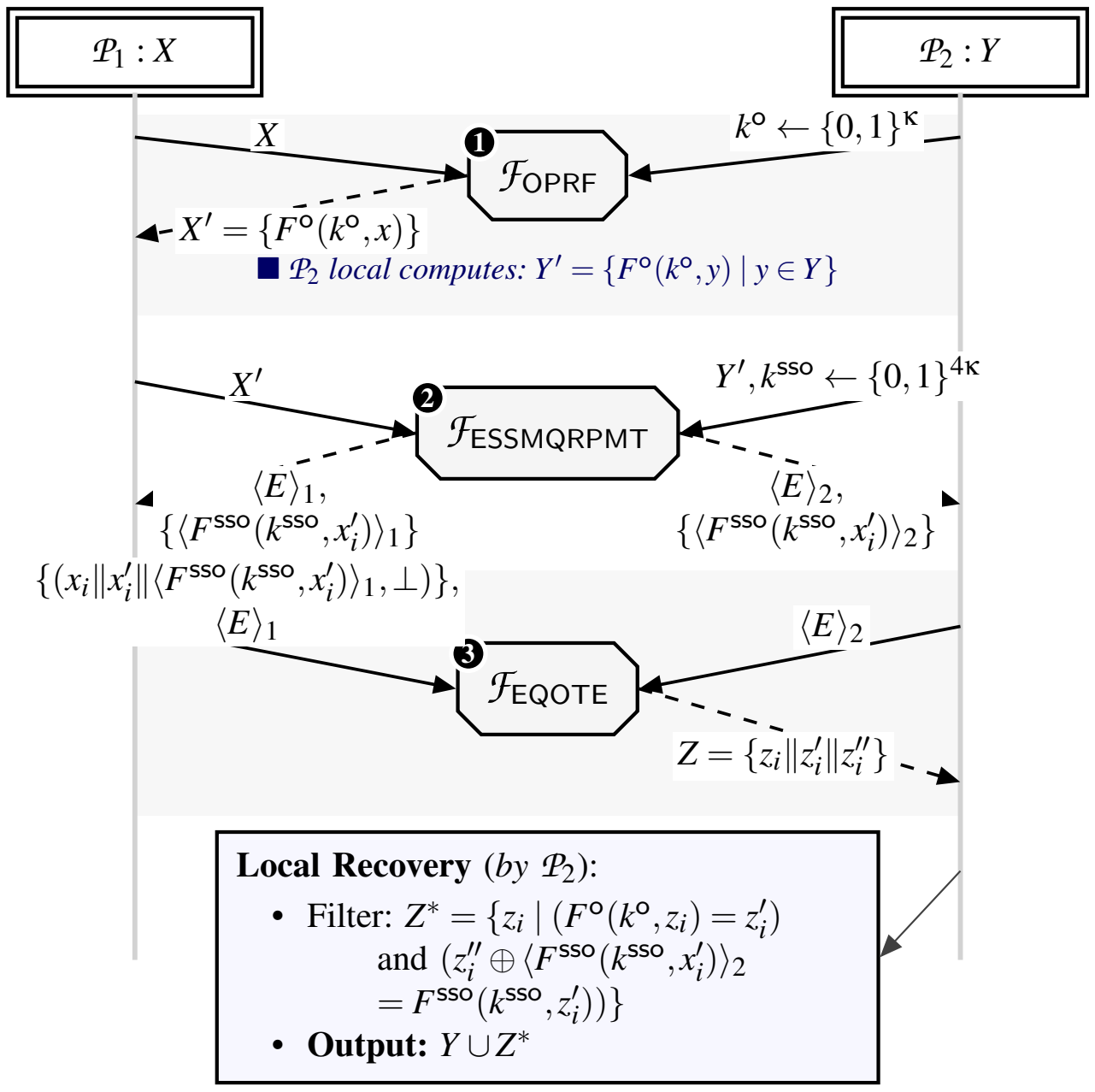
\begin{figure}[htb]
\centering
\begin{tikzpicture}[
    scale=0.86, every node/.style={transform shape},
    node distance=0.8cm and 5.2cm,
    party/.style={draw, thick, fill=white, double, double distance=1.2pt, minimum width=2.2cm, minimum height=0.7cm, font=\sffamily\small\bfseries},
    func/.style={draw, line width=0.8pt, fill=gray!8, chamfered rectangle, inner sep=4pt},
    msg/.style={-{Stealth[inset=0pt, length=5pt, width=4pt]}, line width=0.7pt},
    res/.style={-{Stealth[inset=0pt, length=5pt, width=4pt]}, line width=0.7pt, dashed},
    note/.style={font=\small, black, fill=white, inner sep=1.2pt, align=center},
    stepnum/.style={circle, fill=black, text=white, font=\scriptsize\bfseries, inner sep=1pt, draw=white, line width=1pt}
]

    \node[party] (P1) {$\mathcal{P}_1: X$};
    \node[party, right=5.2cm of P1] (P2) {$\mathcal{P}_2: Y$};

    \begin{scope}
        \fill[gray!6] ($(P1.south)+(0,-0.2)$) rectangle ($(P2.south)+(0,-2.0)$);
        \fill[gray!6] ($(P1.south)+(0,-4.3)$) rectangle ($(P2.south)+(0,-6.5)$);
    \end{scope}
    
    \node[draw, line width=0.8pt, fill=blue!3, below=7.0cm of $(P1)!0.5!(P2)$, text width=5.6cm, align=left, font=\small, inner sep=5pt] (out) {
        \textbf{Local Recovery} (\textit{by} $\mathcal{P}_2$):\\
        \vspace{2pt}
        \quad \textbullet~ Filter: $Z^* = \{z_i \mid (F^\mathsf{o}(k^\mathsf{o},z_i)=z_i^\prime)$\\
        \quad\quad\quad\quad $\text{and } (z_i^{\prime\prime}\oplus \langle F^\mathsf{sso}(k^\mathsf{sso},x^\prime_i)\rangle_2$\\
        \quad\quad\quad\quad $= F^\mathsf{sso}(k^\mathsf{sso},z_i^\prime))\}$\\
        \quad \textbullet~ \textbf{Output:} $Y \cup Z^*$
    };

    \draw[line width=1.1pt, gray!35] (P1.south) -- +(0,-7.8);
    \draw[line width=1.1pt, gray!35] (P2.south) -- +(0,-7.8);

    \node[func, below=0.7cm of $(P1)!0.5!(P2)$] (Foprf) {$\mathcal{F}_{\mathsf{OPRF}}$};
    \node[stepnum, anchor=center] at (Foprf.north west) {1}; 
    
    \draw[msg] ([yshift=-0.4cm]P1.south) -- (Foprf.west) node[pos=0.4, above, note] {$X$};
    \draw[msg] ([yshift=-0.4cm]P2.south) -- (Foprf.east) node[pos=0.4, above, note] {$k^\mathsf{o} \leftarrow \{0,1\}^\kappa$};
    \draw[res] (Foprf.west) -- ([yshift=-1.3cm]P1.south) node[pos=0.5, below, note] {$X' = \{F^\mathsf{o}(k^\mathsf{o}, x)\}$};
    \node[font=\footnotesize, blue!40!black, below=1.7cm of $(P1)!0.5!(P2)$] (Ynote) 
        {$\blacksquare$ \textit{$\mathcal{P}_2$ local computes:} $Y' = \{F^\mathsf{o}(k^\mathsf{o}, y) \mid y \in Y\}$};

    \node[func, below=3.0cm of $(P1)!0.5!(P2)$] (Fmq) {$\mathcal{F}_{\mathsf{ESSMQRPMT}}$};
    \node[stepnum, anchor=center] at (Fmq.north west) {2}; 
    
    \draw[msg] ([yshift=-2.6cm]P1.south) -- (Fmq.west) node[pos=0.4, above, note] {$X'$};
    \draw[msg] ([yshift=-2.6cm]P2.south) -- (Fmq.east) node[pos=0.4, above, note] {$Y', k^\mathsf{sso} \leftarrow \{0,1\}^{4\kappa}$};
    
    \draw[res] (Fmq.west) -- ([yshift=-3.7cm]P1.south) node[pos=0.45, below, note] {$\langle E \rangle_1,$\\$\{\langle F^\mathsf{sso}(k^\mathsf{sso}, x'_i) \rangle_1\}$};
    \draw[res] (Fmq.east) -- ([yshift=-3.7cm]P2.south) node[pos=0.45, below, note] {$\langle E \rangle_2,$\\$\{\langle F^\mathsf{sso}(k^\mathsf{sso}, x'_i) \rangle_2\}$};

    \node[func, below=5.3cm of $(P1)!0.5!(P2)$] (Fote) {$\mathcal{F}_{\mathsf{EQOTE}}$};
    \node[stepnum, anchor=center] at (Fote.north west) {3}; 
    
    \draw[msg] ([yshift=-4.8cm]P1.south) -- (Fote.west) node[pos=0.35, above, note] {$\{(x_i \| x_i^\prime \| \langle F^\mathsf{sso}(k^\mathsf{sso}, x^\prime_i) \rangle_1, \bot)\},$\\$\langle E \rangle_1$};
    \draw[msg] ([yshift=-4.8cm]P2.south) -- (Fote.east) node[pos=0.4, above, note] {$\langle E \rangle_2$};
    
    \draw[res] (Fote.east) -- ([yshift=-6.2cm]P2.south) node[pos=0.45, below, note] {$Z = \{z_i\|z_i^\prime\|z_i^{\prime\prime} \}$};

    \draw[msg, darkgray, thin] ([yshift=-7.0cm]P2.south) -- (out.east);

\end{tikzpicture}
\caption{Overview of our PSU protocol secure against a malicious sender while preventing during-execution leakage.}
\label{psuoverview1}
\end{figure}

Jia et al.~\cite{jszg24} require the MQRPMT output $E=\{e_i\}_{i\in[n]}$ to remain unavailable to the receiver until the final transfer, whereas Pu et al.~\cite{pgt26} treat this timing requirement as an additional concern in the semi-honest receiver setting. We support both interfaces through EMQRPMT and enhanced secret-shared MQRPMT (ESSMQRPMT). Figure~\ref{psuoverview} gives $E$ to $\mathcal{P}_2$ after EMQRPMT, while Figure~\ref{psuoverview1} uses ESSMQRPMT to retain $E$ as Boolean shares and feed them directly to EQOTE, following~\cite{jszg24,tbz25}. In both cases, the equality result at coordinate $i$ must remain bound to the $i$th transfer slot. The open-output path achieves this binding through indexed EQ, while the secret-shared path uses the ordered wires of authenticated GMW.

Figure~\ref{psuoverview1} uses ESSMQRPMT (Figure~\ref{figssmqrpmt}) and EQOTE (Appendix~\ref{sec:ot-preliminaries}). ESSMQRPMT returns Boolean shares of $E$, which EQOTE uses directly as choice shares. This keeps $E$ hidden until the final transfer and preserves the coordinate binding used by the receiver's checks.

At this point, the remaining challenge is to realize EMQRPMT and ESSMQRPMT. Existing MQRPMT protocols~\cite{krtw19,gmr21,jsz22,jszg24,cssw25,zcl23,czz24} cannot be inserted as black boxes. The required construction must simultaneously provide coordinate-aligned PRF shares for the final tuple check, fix the malicious sender's effective ordered queries before the OKVS is sent, bind each equality input to the corresponding transfer coordinate, and retain symmetric-key $O(n)$ overhead. Ordinary membership correctness implies none of these cross-phase properties, while the PSU proof needs all of them jointly.

\noindent\textbf{Challenge 3: How to construct a linear-time EMQRPMT and ESSMQRPMT based solely on symmetric-key operations for a malicious-sender-secure PSU}. The first obstacle is to obtain the PRF shares required by the final tuple check while fixing the ordered query behind every coordinate. SSOPRF~\cite{bips18,aprr24,ybhk25,ylsd25,abbk26} provides the right algebraic interface, but coordinate-wise share reconstruction alone does not determine when a malicious receiver's queries become fixed. Our composition requires each effective query to be fixed before $\mathcal{P}_2$ sends the OKVS and the two shares to reconstruct the PRF evaluation at that fixed query. We obtain this interface by retaining the APRR24 evaluator and adding two checks to its existing correlations. The first preprocesses a one-sided authenticated random-input correlation and opens an XOR correction to the receiver's query. The second binds the receiver's random ternary-OT choices to the preceding linear computation. Both checks use the one-sided authenticated-correlation and cut-and-choose techniques of ABHNS26~\cite{abbk26} and finish before the OKVS is sent.

The required corruption direction follows from the PSU output semantics. Changing a member bit from $1$ to $0$ can release only an item already in $Y$, leaving the union unchanged, whereas changing a nonmember bit from $0$ to $1$ can hide an item in $X\setminus Y$ and must remain negligible. We therefore protect against a malicious SSOPRF receiver $\mathcal{P}_1$, which is the malicious PSU sender and holds the ordered queries, while the SSOPRF sender $\mathcal{P}_2$ remains semi-honest. Fully malicious SSOPRF protocols~\cite{ybhk25,abbk26} protect an additional corruption direction that this composition does not use and increase the total cost by more than two orders of magnitude in our setting. Deriving the exact one-sided guarantee from the PSU semantics preserves the property needed by the final extraction without that additional cost.

The open-output equality step presents a second coordinate-binding problem. Its output $e_i$ selects the $i$th OTE branch, so the proof needs an effective comparison input tied to that exact coordinate. An ordinary batched OPRF evaluation binds an output to a value but not to its position in the PSU execution. A malicious OPRF receiver could otherwise move a valid response between coordinates, recreating the mix-and-match problem after the ordered SSOPRF has already fixed its queries.

Our indexed EQ addresses this problem before the OPRF is evaluated. Each party binds its full comparison value to the global coordinate and evaluates the indexed value under a fresh OPRF key. The same global coordinate identifies the SSOPRF share, the OKVS decoding, the equality comparison, and the final transfer slot. Consequently, the effective OPRF input extracted at coordinate $i$ cannot be reassigned to another slot without an input collision or a correct prediction of the receiver's OPRF value. Party $\mathcal{P}_1$ sends its ordered OPRF values, and $\mathcal{P}_2$ compares them with its local evaluations. A mismatch sets $e_i=0$ rather than causing an abort, so a malicious $\mathcal{P}_1$ can suppress a true equality but cannot create a false one except with negligible probability. At a nonmember position, the comparison value held by $\mathcal{P}_2$ remains computationally indistinguishable from uniform given the preceding transcript, which yields the hidden-target bound.

For SSEQ, one-sided authenticated GMW following TinyOT~\cite{nnob12} directly compares the full ordered vectors and returns Boolean shares. Its authenticated input wires fix the malicious party's effective value at each coordinate, while the hidden-target argument prevents an arbitrary value from creating a false equality at a nonmember coordinate except with negligible probability. Appendix~\ref{secssoprf} proves the ordered-query and joint-reconstruction properties of SSOPRF, Appendix~\ref{seceq} gives both equality protocols, and Appendix~\ref{app:ssmqrpmt} proves the hidden-value bound.

\begin{figure}[htb]
\centering
\begin{tikzpicture}[
    scale=0.9, every node/.style={transform shape},
    node distance=0.8cm and 4.2cm, 
    party/.style={draw, thick, fill=white, double, double distance=1.2pt, minimum width=2.2cm, minimum height=0.7cm, font=\sffamily\small\bfseries},
    func/.style={draw, line width=0.8pt, fill=gray!8, chamfered rectangle, inner sep=4pt},
    msg/.style={-{Stealth[inset=0pt, length=5pt, width=4pt]}, line width=0.7pt},
    res/.style={-{Stealth[inset=0pt, length=5pt, width=4pt]}, line width=0.7pt, dashed},
    note/.style={font=\small, black, fill=white, inner sep=1.2pt, align=center},
    stepnum/.style={circle, fill=black, text=white, font=\scriptsize\bfseries, inner sep=1pt, draw=white, line width=1pt}
]

    \node[party] (P1) {$\mathcal{P}_1: X$};
    \node[party, right=4.2cm of P1] (P2) {$\mathcal{P}_2: Y$};

    \begin{scope}
        \fill[gray!6] ($(P1.south)+(0,-0.2)$) rectangle ($(P2.south)+(0,-2.1)$);
        \fill[gray!6] ($(P1.south)+(0,-5.5)$) rectangle ($(P2.south)+(0,-6.9)$);
    \end{scope}
    
    \draw[line width=1.1pt, gray!35] (P1.south) -- +(0,-7.4);
    \draw[line width=1.1pt, gray!35] (P2.south) -- +(0,-7.4);

    \node[func] (Fss) at ([yshift=-0.8cm]$(P1)!0.5!(P2)$) {$\mathcal{F}_{\mathsf{SSOPRF}}$};
    \node[stepnum, anchor=center] at (Fss.north west) {1};
    
    \draw[msg] ([yshift=-0.4cm]P1.south) -- (Fss.west) node[pos=0.4, above, note] {$X$};
    \draw[msg] ([yshift=-0.4cm]P2.south) -- (Fss.east) node[pos=0.4, above, note] {$k^\mathsf{sso}$};
    
    \draw[res] (Fss.west) -- ([yshift=-1.2cm]P1.south) node[pos=0.45, below, note] {$\langle X^\prime \rangle_1 = \{\langle x_i^\prime \rangle_1\}$};
    \draw[res] (Fss.east) -- ([yshift=-1.2cm]P2.south) node[pos=0.45, below, note] {$\langle X^\prime \rangle_2 = \{\langle x_i^\prime \rangle_2\}$};
    
    \node[font=\footnotesize, blue!40!black] (Ynote) at ([yshift=-1.8cm]$(P1)!0.5!(P2)$)
        {$\blacksquare$ \textit{$\mathcal{P}_2$ local computes:} $Y^\prime = \{F^\mathsf{sso}(k^\mathsf{sso}, y) \mid y \in Y\}$};
    
    \draw[msg] ([yshift=-3.0cm]P2.south) -- ([yshift=-3.0cm]P1.south) 
        node[pos=0.5, above, note] {\textcolor{blue!50!black}{\textit{Encode:} $P \leftarrow \mathsf{Encode}(\{(y, F^{\mathsf{sso}}(k^\mathsf{sso},y)) \mid y \in Y\})$}\\[2pt]
        OKVS $P$};
    \node[stepnum] at ($(P2.south)+(-0.3,-3.0)$) {2}; 

    \node[draw, thick, dashed, fill=blue!3, font=\small, text width=5.6cm, align=left, inner sep=6pt] 
        (local) at ([yshift=-4.6cm]$(P1)!0.5!(P2)$) {
        \textbf{Local Computation (Steps 3-4):} \\[4pt]
        $\bullet$ $\mathcal{P}_1$ decodes $t_i \leftarrow \mathsf{Decode}(P, x_i)$,\\
        \hspace*{1em} sets $q_{i,1} = \langle x_i^\prime \rangle_1 \oplus t_i$ \\[4pt]
        $\bullet$ $\mathcal{P}_2$ sets $q_{i,2} = \langle x_i^\prime \rangle_2$
    };

    \node[func] (Feq) at ([yshift=-6.2cm]$(P1)!0.5!(P2)$) {$\mathcal{F}_{\mathsf{EQ}}$};
    \node[stepnum, anchor=center] at (Feq.north west) {5};
    
    \draw[msg] ([yshift=-5.8cm]P1.south) -- (Feq.west) node[pos=0.4, above, note] {$q_{i,1}$};
    \draw[msg] ([yshift=-5.8cm]P2.south) -- (Feq.east) node[pos=0.4, above, note] {$q_{i,2}$};
    \draw[res] (Feq.east) -- ([yshift=-6.6cm]P2.south) node[pos=0.5, below, note] {$e_i$};

    \node[draw, thick, fill=blue!3, text width=2.4cm, align=left, font=\small, inner sep=4pt] (out1) at ([yshift=-8.0cm]P1.south) {
        \textbf{Output at $\mathcal{P}_1$:}\\[2pt]
        $\langle X^\prime \rangle_1$
    };
    \draw[msg, darkgray, thin] ([yshift=-7.2cm]P1.south) -- (out1.north);

    \node[draw, thick, fill=blue!3, text width=2.4cm, align=left, font=\small, inner sep=4pt] (out2) at ([yshift=-8.0cm]P2.south) {
        \textbf{Output at $\mathcal{P}_2$:}\\[2pt]
        $E = \{e_i\}_{i\in[n]}$\\
        $\langle X^\prime \rangle_2$
    };
    \draw[msg, darkgray, thin] ([yshift=-7.2cm]P2.south) -- (out2.north);

\end{tikzpicture}
\caption{Overview of our EMQRPMT protocol.}
\label{mqrpmtoverview}
\end{figure}
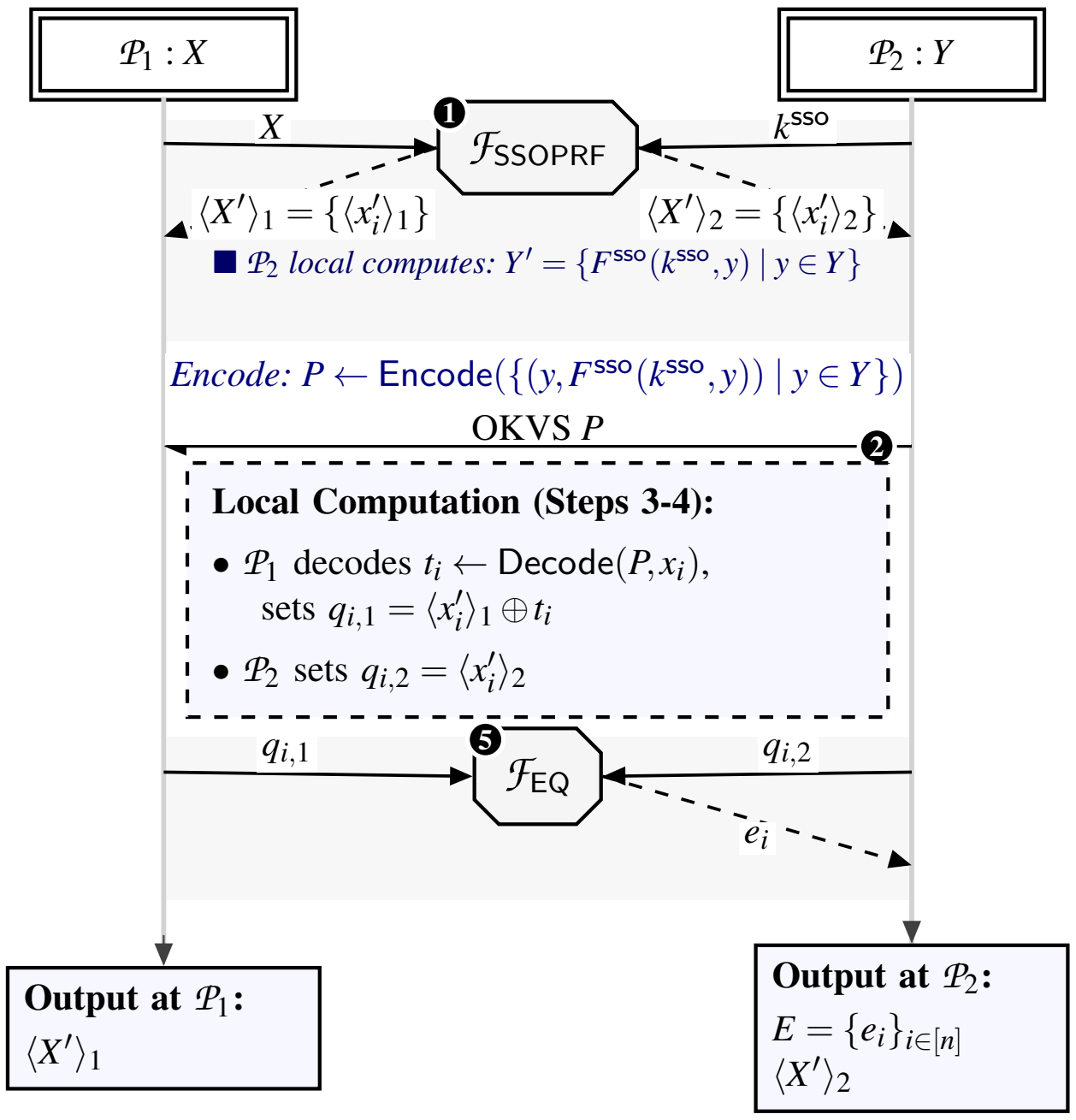

Prior PSU protocols based on symmetric-key operations~\cite{jsz22,gmr21,jszg24,cssw25} typically combine cuckoo hashing~\cite{cuckoo04} with super-linear secret-shared permutations~\cite{cm13,cgp20}. Replacing only the permutation with the linear SSOPRF-based construction of Peceny et al.~\cite{prrs25} still leaves the cuckoo table and approximately $1.3n$ equality tests and OTE invocations. Our construction removes the bucket-alignment machinery itself: SSOPRF preserves the sender's coordinates, while OKVS~\cite{gprt21,rr22,bpsy23} represents the receiver's key--value map. Exactly $n$ positions then enter the equality and transfer stages. The linear structure follows from this composition of SSOPRF and OKVS, rather than from substituting one primitive within the existing cuckoo-hashing layout.

Figure~\ref{mqrpmtoverview} illustrates the high-level execution flow of EMQRPMT. Within SSOPRF, PSU sender $\mathcal{P}_1$ acts as the receiver with its ordered input vector $X$, while PSU receiver $\mathcal{P}_2$ acts as the sender with a fresh key $k^\mathsf{sso}$. The parties obtain coordinate-aligned shares $\langle X^\prime\rangle_1$ and $\langle X^\prime\rangle_2$, with one effective query fixed at every coordinate before $\mathcal{P}_2$ sends the next message. Party $\mathcal{P}_2$ evaluates the PRF on $Y$, encodes the resulting key--value pairs into an OKVS $P$, and sends $P$ to $\mathcal{P}_1$. For each coordinate, $\mathcal{P}_1$ decodes $t_i$ and sets $q_{i,1}=\langle x_i^\prime\rangle_1\oplus t_i$, while $\mathcal{P}_2$ sets $q_{i,2}=\langle x_i^\prime\rangle_2$. Before the OPRF evaluation, each $q_{i,j}$ is bound to the global index $i$. If $x_i\in Y$, OKVS correctness gives $q_{i,1}=q_{i,2}$, the indexed OPRF values match, and $\mathcal{P}_2$ sets $e_i=1$. If $x_i\notin Y$, the value compared with $\mathcal{P}_1$'s fixed input remains hidden, and Appendix~\ref{app:ssmqrpmt} bounds the probability of a false positive. Party $\mathcal{P}_2$ obtains $E$, while both parties retain their SSOPRF shares for the subsequent OTE consistency check.

ESSMQRPMT instead invokes one-sided authenticated GMW directly on the full ordered comparison vectors. The circuit returns Boolean shares of $E$, which EQOTE consumes directly, and binds each output share to the corresponding authenticated input wire. The global coordinate follows the sender's state through SSOPRF, OKVS decoding, equality, and the final transfer. Together, these choices turn EMQRPMT into the state-binding component needed by PSU and close the mix-and-match gap without public-key consistency proofs.

\section{Recent Work}

Most existing PSU protocols target the semi-honest setting, and to the best of our knowledge only~\cite{hn12,ghll22,pgt26} address malicious adversaries, as summarized in Table~\ref{theoretical-comparison}.
Early constructions relied on homomorphic encryption~\cite{ks05,f07,hn12,dc17}, where evaluating encrypted polynomials on each element incurs prohibitive computational overhead and limits them to theoretical interest.
Hazay and Nissim~\cite{hn12} further observed that malicious PSU becomes trivial if the sender reveals its set in the clear, underscoring an inherent asymmetry in which an overly powerful receiver can extract the sender's items by submitting random inputs to the ideal functionality.
However, Jia et al.~\cite{jsz22} later showed that~\cite{hn12} is insecure due to a bucketing flaw that lets the receiver distinguish buckets containing set-difference items from those without.
Separately, Blanton and Aguiar~\cite{ba12} proposed a circuit-based PSU protocol built on generic secure multiparty computation (MPC), which likewise suffers from high evaluation overhead.

A major breakthrough arrived in 2019 when Kolesnikov et al.~\cite{krtw19} introduced the first symmetric-key PSU protocol, shaping the design of subsequent constructions.
Building on~\cite{krtw19}, Garimella et al.~\cite{gmr21} and Jia et al.~\cite{jsz22} incorporated oblivious shuffling~\cite{cm13,cgp20} to achieve roughly a $2\times$ speedup.
Later, Zhang et al.~\cite{zcl23} proposed two linear-complexity protocols based on symmetric-key encryption with generic MPC and on re-randomizable public-key encryption, respectively, while Chen et al.~\cite{czz24} achieved linear complexity with stronger practical efficiency under the DDH assumption.

Subsequent constructions further examined ``during-execution leakage,'' identified by Jia et al.~\cite{jszg24}, wherein the standard PSU functionality can leak the intersection size if a receiver aborts prematurely.
Chandran et al.~\cite{cssw25} constructed an efficient PSU protocol from any cuckoo-hashing or simple-hashing circuit PSI over PRF values to obtain shares of the intersection indicator bits, yet the resulting OT-based protocol remains vulnerable to during-execution leakage.
For the balanced setting, Tu et al.~\cite{tbz25} eliminated this leakage in the model of~\cite{jszg24} while reducing computational overhead compared to~\cite{jszg24,zcl23}.
More recently, Piske and Trieu~\cite{pt26} leveraged invertible Bloom filters to construct efficient protocols, though their designs support only two-sided PSU.

Work on malicious-sender PSU remains scarce and computationally expensive.
Gordon et al.~\cite{ghll22} proposed both semi-honest and malicious-sender protocols, but their reliance on homomorphic encryption, public-key commitments, and zero-knowledge proofs makes them impractical.
Most recently, Pu et al.~\cite{pgt26} presented a one-way malicious-sender protocol alongside a two-sided maliciously secure protocol.
They noted that during-execution leakage~\cite{jszg24} is unnecessary in the semi-honest setting and argued that the receiver's inherent power makes meaningful malicious-receiver security hard to formulate and achieve in standard one-way PSU.
Nevertheless, their one-way malicious-sender protocol still relies heavily on public-key operations and remains inefficient.
In contrast, our work achieves malicious-sender security in the standard one-way setting exclusively from symmetric-key techniques beyond base OTs.

\section{Preliminaries}

\subsection{Notations}

We consider a sender $\mathcal{P}_1$ with input $X$ and a receiver $\mathcal{P}_2$ with input $Y$, where $X,Y\subset\{0,1\}^{\ell}$, $|X|=|Y|=n$, and $\ell$ is the item length. Let $\epsilon$ denote the OKVS redundancy rate, giving encoding length $m=\epsilon n$, and let $[n]=\{1,\ldots,n\}$. We use $\lambda$ and $\kappa$ for the statistical and computational security parameters. We write $a\|b$ for concatenation. The symbols $\langle\cdot\rangle_1$ and $\langle\cdot\rangle_2$ denote shares held by $\mathcal{P}_1$ and $\mathcal{P}_2$, with $\langle v\rangle_1\oplus\langle v\rangle_2=v$ for any value $v$.

\subsection{PSU}

PSU allows two parties to compute the union of their private sets without revealing the intersection. In our setting, $\mathcal{P}_2$ obtains the union while $\mathcal{P}_1$ learns nothing. We assume static corruption and stand-alone sequential composition. Malicious-sender security is with abort, as captured by $\mathcal{F}_{\mathsf{PSU}}$ in Figure~\ref{psu_functionality}.

\begin{figure}[htb]
\centering
\begin{tcolorbox}[
    colback=white,
    colframe=black,
    arc=0mm,
    boxrule=0.5pt,
    left=6pt,
    right=6pt,
    top=4pt,
    bottom=4pt,
    sharp corners,
    width=\linewidth,
    enhanced
]
    \noindent \textsc{Parameters}: Input sizes $n$, item length $\ell$, and two parties: sender $\mathcal{P}_1$ and receiver $\mathcal{P}_2$.

    \noindent \textsc{Functionality}:
    Wait for a set $X \subset \{0, 1\}^\ell$ from party $\mathcal{P}_1$.
    Wait for a set $Y \subset \{0, 1\}^\ell$ from party $\mathcal{P}_2$.
    If an input is malformed, $|X|>n$, or $|Y|\neq n$, send $\perp$ to $\mathcal{P}_2$ and halt.
    Before the output is delivered, a corrupted $\mathcal{P}_1$ may abort. In this case, send $\perp$ to $\mathcal{P}_2$ and halt.
    Send $X \cup Y$ to party $\mathcal{P}_2$ and halt.
\end{tcolorbox}
\caption{Ideal functionality $\mathcal{F}_\mathsf{PSU}$ for PSU.}
\label{psu_functionality}
\end{figure}

\subsection{OPRF}

OPRF~\cite{cm20,rr22} lets its receiver obtain a PRF evaluation on a private input while hiding the input from the sender and the key from the receiver. Figure~\ref{figoprf} defines $\mathcal{F}_{\mathsf{OPRF}}$. We also use SSOPRF~\cite{bips18,aprr24,ybhk25,ylsd25,abbk26}, whose functionality $\mathcal{F}_{\mathsf{SSOPRF}}$ in Figure~\ref{figssoprf} outputs additive shares of the PRF value. In our composition, PSU sender $\mathcal{P}_1$, which may be malicious, is the SSOPRF receiver and query holder, while PSU receiver $\mathcal{P}_2$ is the sender and key holder. The outer OPRF and SSOPRF use $F^\mathsf{o}$ and $F^\mathsf{sso}$, respectively. 

\begin{figure}[htb]
\centering
\begin{tcolorbox}[
    colback=white,
    colframe=black,
    arc=0mm,
    boxrule=0.5pt,
    left=6pt,
    right=6pt,
    top=4pt,
    bottom=4pt,
    sharp corners,
    width=\linewidth,
    enhanced
]
    \noindent \textsc{Parameters}: A PRF $F:\{0,1\}^{\kappa}\times\{0,1\}^{L}\rightarrow\{0,1\}^{\mathsf{out}}$, security parameter $\kappa$, and input size $n$.

    \noindent \textsc{Functionality}:
    Wait for a key $k \in \{0,1\}^\kappa$ from $\mathcal{P}_2$.
    Wait for an ordered vector $X=(x_1,\ldots,x_n)\in(\{0,1\}^{L})^n$ from $\mathcal{P}_1$.
    Send the coordinate-aligned vector $(F(k,x_1),\ldots,F(k,x_n))$ to $\mathcal{P}_1$ and halt.
\end{tcolorbox}
\caption{Ideal functionality $\mathcal{F}_{\mathsf{OPRF}}$ for OPRF.}
\label{figoprf}
\end{figure}

\begin{figure}[htb]
\centering
\begin{tcolorbox}[
    colback=white,
    colframe=black,
    arc=0mm,
    boxrule=0.5pt,
    left=6pt,
    right=6pt,
    top=4pt,
    bottom=4pt,
    sharp corners,
    width=\linewidth,
    enhanced
]
    \noindent \textsc{Parameters}: Output length $\mathsf{out2}$, security parameter $\kappa$, and input size $n$.

    \noindent \textsc{Functionality}:
    Wait for a key $k^\mathsf{sso} \in \{0,1\}^{4\kappa}$ from $\mathcal{P}_2$.
    Wait for an ordered vector $X=(x_1,\ldots,x_n)\in(\{0,1\}^*)^n$ from $\mathcal{P}_1$.
    Independently sample $s_{1,i}\leftarrow\{0,1\}^{\mathsf{out2}}$ and set $s_{2,i}=F^\mathsf{sso}(k^\mathsf{sso},x_i)\oplus s_{1,i}$ for every $i\in[n]$.
    Send $(s_{1,1},\ldots,s_{1,n})$ to $\mathcal{P}_1$ and $(s_{2,1},\ldots,s_{2,n})$ to $\mathcal{P}_2$, then halt.
\end{tcolorbox}
\caption{Ideal functionality $\mathcal{F}_{\mathsf{SSOPRF}}$ for SSOPRF.}
\label{figssoprf}
\end{figure}

\subsection{OKVS}

An OKVS~\cite{gprt21,rr22,bpsy23} encodes $n$ key-value pairs and hides the keys when the values are pseudorandom. Let $\mathcal{K}$ and $\mathcal{V}$ denote the key and value domains. It provides two algorithms:
\begin{itemize}[leftmargin=*, itemindent=0em, itemsep=0.0em]
  \item $\mathsf{Encode}(\{(k_i, v_i)\}_{i\in[n]})$: A randomized algorithm that outputs an encoding $P\in\mathcal{V}^m$, where $m=\epsilon n$, or $\perp$.

  \item $\mathsf{Decode}(P,k)$: A deterministic algorithm that outputs $v\in\mathcal{V}$ for an encoding $P$ and key $k\in\mathcal{K}$.
\end{itemize}

A secure OKVS satisfies three properties:
\begin{itemize}[leftmargin=*, itemindent=0em,itemsep=0.0em]
\item \noindent\textbf{Correctness with negligible failure}. Encoding fails with probability at most $2^{-\lambda}$. If $P\neq\perp$, then $\mathsf{Decode}(P,k_i)=v_i$ for all $i\in[n]$.

\item\noindent\textbf{Obliviousness}. Encodings of the same uniformly random values under two sets of distinct keys are computationally indistinguishable.

\item\noindent \textbf{Randomness of non-input decodings}. For uniform input values $\{v_i\}_{i\in[n]}$ and any $k\notin\{k_1,\dots,k_n\}$, $\mathsf{Decode}(P,k)$ is computationally indistinguishable from a uniform value in $\mathcal{V}$.
\end{itemize}

\subsection{Equality}

The functionality $\mathcal{F}_{\mathsf{EQ}}$ in Figure~\ref{figeq} captures equality together with the offline candidate tests available to the receiver. The secret-shared functionality $\mathcal{F}_{\mathsf{SSEQ}}$ in Figure~\ref{figsseq} instead distributes the equality vector as Boolean shares. 

\begin{figure}[htb]
\centering
\begin{tcolorbox}[
    colback=white,
    colframe=black,
    arc=0mm,
    boxrule=0.5pt,
    left=6pt,
    right=6pt,
    top=4pt,
    bottom=4pt,
    sharp corners,
    width=\linewidth,
    enhanced
]
    \noindent \textsc{Parameters}: Number of instances $n$, input length $\mathsf{out2}$, and two parties $\mathcal{P}_1$ and $\mathcal{P}_2$.

    \noindent \textsc{Functionality}:
    Wait for $A=(a_1,\ldots,a_n)$ from $\mathcal{P}_1$ and $B=(b_1,\ldots,b_n)$ from $\mathcal{P}_2$, where every entry is an $\mathsf{out2}$-bit string. A corrupted $\mathcal{P}_1$ may use $\perp$ at any coordinate or abort before delivery. If either input is malformed, send $\perp$ to $\mathcal{P}_2$ and halt.
    Set $E=(e_1,\ldots,e_n)$, where $e_i=[a_i=b_i]$ and $\perp$ is unequal to every valid input. Send $E$ to $\mathcal{P}_2$ and no output to $\mathcal{P}_1$.
    Give $\mathcal{P}_2$ access to $\mathsf{Test}_i(a)=[a=a_i]$ for every $i\in[n]$ and $a\in\{0,1\}^{\mathsf{out2}}$.
\end{tcolorbox}
\caption{Equality functionality $\mathcal{F}_{\mathsf{EQ}}$.}
\label{figeq}
\end{figure}

\begin{figure}[htb]
\centering
\begin{tcolorbox}[
    colback=white,
    colframe=black,
    arc=0mm,
    boxrule=0.5pt,
    left=6pt,
    right=6pt,
    top=4pt,
    bottom=4pt,
    sharp corners,
    width=\linewidth,
    enhanced
]
    \noindent \textsc{Parameters}: Number of instances $n$, input length $\mathsf{out2}$, and two parties $\mathcal{P}_1$ and $\mathcal{P}_2$.

    \noindent \textsc{Functionality}:
    Wait for vectors $A=(a_1,\ldots,a_n)$ from $\mathcal{P}_1$ and $B=(b_1,\ldots,b_n)$ from $\mathcal{P}_2$, where every entry is an $\mathsf{out2}$-bit string.
    If an input is malformed, send $\perp$ to $\mathcal{P}_2$ and halt.
    A corrupted $\mathcal{P}_1$ may abort before the outputs are delivered, in which case send $\perp$ to $\mathcal{P}_2$ and halt.
    Compute $E=(e_1,\ldots,e_n)$, where $e_i=[a_i=b_i]$.
    Sample $\langle E\rangle_1\leftarrow\{0,1\}^n$ uniformly and set $\langle E\rangle_2=E\oplus\langle E\rangle_1$.
    Send $\langle E \rangle_1$ to $\mathcal{P}_1$ and $\langle E \rangle_2$ to $\mathcal{P}_2$, then halt.
\end{tcolorbox}
\caption{SSEQ functionality $\mathcal{F}_{\mathsf{SSEQ}}$.}
\label{figsseq}
\end{figure}

\section{Our PSU Protocol}

This section presents our suite of efficient linear PSU protocols. We first introduce EMQRPMT, a core primitive that augments membership testing with PRF-based input bindings. Building on EMQRPMT, we construct our malicious-sender-secure PSU protocol, and further provide two extensions: a secret-shared variant that eliminates during-execution leakage, and a streamlined variant for the semi-honest setting.

\subsection{Our EMQRPMT Construction}

The primary objective of our EMQRPMT is to enable the receiver to identify elements in the intersection while simultaneously generating PRF-based bindings that enforce the consistency needed by the subsequent OT phase. Figure~\ref{figrpmt} gives its output interface, and the ideal functionality $\mathcal{F}_{\mathsf{ESSMQRPMT}}$ for its secret-shared variant is shown in Figure~\ref{figssmqrpmt}.

\begin{figure}[htb]
\centering
\begin{tcolorbox}[
    colback=white,
    colframe=black,
    arc=0mm,
    boxrule=0.5pt,
    left=6pt,
    right=6pt,
    top=4pt,
    bottom=4pt,
    sharp corners,
    width=\linewidth,
    enhanced
]
    \noindent \textsc{Parameters}: Input sizes $n$, item length $\ell$, PRF output length $\mathsf{out2}$, security parameter $\kappa$, and two parties: sender $\mathcal{P}_1$ and receiver $\mathcal{P}_2$.

    \noindent \textsc{Interface}:
    Wait for a vector $X = (x_1, \cdots, x_{n}) \in (\{0, 1\}^\ell)^{n}$ from the sender $\mathcal{P}_1$.
    Wait for a set $Y \subset \{0, 1\}^\ell$ and a key $k^\mathsf{sso}\in\{0,1\}^{4\kappa}$ from the receiver $\mathcal{P}_2$.
    Compute a vector $E = (e_1, \dots, e_{n}) \in \{0, 1\}^{n}$, where $e_i = 1$ if $x_i \in Y$ and $e_i = 0$ otherwise.
    Independently sample $s_{1,i}\leftarrow\{0,1\}^{\mathsf{out2}}$ and set $s_{2,i}=F^\mathsf{sso}(k^\mathsf{sso},x_i)\oplus s_{1,i}$ for every $i\in[n]$. Send $(s_{1,1},\ldots,s_{1,n})$ to $\mathcal{P}_1$.
    If $\mathcal{P}_1$ is corrupted, it may independently mark coordinates for suppression without receiving $E$. Set every marked coordinate to $0$. It may instead abort, in which case send $\perp$ to $\mathcal{P}_2$ and halt.
    Send $E$ and $(s_{2,1},\ldots,s_{2,n})$ to $\mathcal{P}_2$. The receiver retains the per-coordinate offline test interface of $\mathcal{F}_{\mathsf{EQ}}$.
\end{tcolorbox}
\caption{Output interface of EMQRPMT.}
\label{figrpmt}
\end{figure}

\begin{figure}[htb]
\centering
\begin{tcolorbox}[
    colback=white,
    colframe=black,
    arc=0mm,
    boxrule=0.5pt,
    left=6pt,
    right=6pt,
    top=4pt,
    bottom=4pt,
    sharp corners,
    width=\linewidth,
    enhanced
]
    \noindent \textsc{Parameters}: Input sizes $n$, item length $\ell$, PRF output length $\mathsf{out2}$, security parameter $\kappa$, and two parties: sender $\mathcal{P}_1$ and receiver $\mathcal{P}_2$.

    \noindent \textsc{Functionality}:
    Receive $X=(x_1,\ldots,x_n)\in(\{0,1\}^\ell)^n$ from $\mathcal{P}_1$ and an $n$-element set $Y\subseteq\{0,1\}^\ell$ and key $k^\mathsf{sso}$ from $\mathcal{P}_2$. The receiver draws this private key uniformly from $\{0,1\}^{4\kappa}$ for this call, independently of $X$, $Y$ and the sender's prior state.
    For each $i\in[n]$, sample $s_{1,i}\leftarrow\{0,1\}^{\mathsf{out2}}$ independently and set $s_{2,i}=F^\mathsf{sso}(k^\mathsf{sso},x_i)\oplus s_{1,i}$. Give $(s_{1,i})_{i\in[n]}$ to $\mathcal{P}_1$.
    If $\mathcal{P}_1$ is corrupted, give its simulator $P\leftarrow\mathsf{Encode}(\{(y,F^\mathsf{sso}(k^\mathsf{sso},y))\mid y\in Y\})$ as leakage, using the encoder of Figure~\ref{mqrpmt} with fresh coins. On encoding failure, signal $\perp$ and halt. After receiving $P$, the simulator may mark coordinates for suppression. A corrupted $\mathcal{P}_1$ may abort before output delivery, in which case send $\perp$ to $\mathcal{P}_2$ and halt.
    Set $e_i=[x_i\in Y]$ at each unmarked coordinate and $e_i=0$ at each marked coordinate. Sample $\langle E\rangle_1\leftarrow\{0,1\}^n$ and set $\langle E\rangle_2=E\oplus\langle E\rangle_1$. Give $\langle E\rangle_1$ to $\mathcal{P}_1$ and $(\langle E\rangle_2,(s_{2,i})_{i\in[n]})$ to $\mathcal{P}_2$.
\end{tcolorbox}
\caption{Ideal functionality $\mathcal{F}_{\mathsf{ESSMQRPMT}}$ for ESSMQRPMT.}
\label{figssmqrpmt}
\end{figure}

Our linear EMQRPMT construction, detailed in Figure~\ref{mqrpmt}, leverages the efficiency of OKVS and SSOPRF to achieve strict $\mathcal{O}(n)$ complexity while avoiding hashing-bucket alignment, such as cuckoo hashing~\cite{cuckoo04}. The execution proceeds as follows. First, within $\mathcal{F}_{\mathsf{SSOPRF}}$, $\mathcal{P}_1$ acts as the SSOPRF receiver with the ordered input vector $X$, while $\mathcal{P}_2$ acts as the SSOPRF sender with key $k^\mathsf{sso}$. This functionality provides $\mathcal{P}_1$ and $\mathcal{P}_2$ with coordinate-aligned shares $\langle X^\prime\rangle_1$ and $\langle X^\prime\rangle_2$ of the PRF evaluations for $\mathcal{P}_1$'s queries, while $\mathcal{P}_2$ concurrently evaluates the exact PRF values for its own set $Y$. For the concrete realization, the effective query at every coordinate is fixed before the next message, and the two shares at that coordinate jointly reconstruct the PRF evaluation of the fixed query. Next, $\mathcal{P}_2$ constructs an OKVS $P$ by encoding $\{(y,F^\mathsf{sso}(k^\mathsf{sso},y))\mid y\in Y\}$ and transmits $P$ to $\mathcal{P}_1$. Upon receiving $P$, $\mathcal{P}_1$ locally decodes it for each $x_i$ to obtain a payload $t_i$, which it masks with its SSOPRF share to compute $q_{i,1}=\langle F^\mathsf{sso}(k^\mathsf{sso},x_i)\rangle_1\oplus t_i$. Simultaneously, $\mathcal{P}_2$ sets $q_{i,2}=\langle F^\mathsf{sso}(k^\mathsf{sso},x_i)\rangle_2$. Finally, the parties invoke $\mathcal{F}_{\mathsf{EQ}}$ once on the ordered comparison vectors. If $x_i\in Y$, OKVS correctness gives $q_{i,1}=q_{i,2}$ and hence $e_i=1$. If the fixed query is a nonmember, the value compared against the malicious party's input remains hidden, so equality occurs only with the error probability analyzed in Appendix~\ref{app:ssmqrpmt}.

\begin{figure}[htb]
\centering
\begin{tcolorbox}[
    colback=white,
    colframe=gray!60,
    arc=0mm,
    boxrule=0.5pt,
    left=6pt,
    right=6pt,
    top=4pt,
    bottom=4pt,
    sharp corners,
    width=\linewidth,
    enhanced
]
\textbf{Input}: The sender $\mathcal{P}_1$ holds a private set $X$, and the receiver $\mathcal{P}_2$ holds a private set $Y$.\\
\textbf{Output}: $\mathcal{P}_1$ outputs $\langle X^\prime\rangle_1=\{\langle F^{\mathsf{sso}}(k^\mathsf{sso},x)\rangle_1\mid x\in X\}$. $\mathcal{P}_2$ outputs $E=(e_1,\ldots,e_n)$ and $\langle X^\prime\rangle_2=\{\langle F^{\mathsf{sso}}(k^\mathsf{sso},x)\rangle_2\mid x\in X\}$, where $e_i=1$ if and only if $x_i\in Y$.\\
\textbf{Common}: An OKVS construction $(\mathsf{Encode},\mathsf{Decode})$, $F^\mathsf{sso}: \{0,1\}^{4\kappa} \times \{0,1\}^\ell \rightarrow \{0,1\}^{\mathsf{out2}}$, and the ideal functionalities $\mathcal{F}_{\mathsf{SSOPRF}}$ and $\mathcal{F}_{\mathsf{EQ}}$.
\begin{enumerate}[leftmargin=*, itemindent=0em,itemsep=0.0em]
\item Let $X=(x_1,\ldots,x_n)$. Party $\mathcal{P}_1$ acts as the SSOPRF receiver with ordered queries $X$, and $\mathcal{P}_2$ acts as the SSOPRF sender with key $k^\mathsf{sso}\in\{0,1\}^{4\kappa}$. They invoke $\mathcal{F}_{\mathsf{SSOPRF}}$ and obtain the coordinate-aligned shares $\langle X^\prime\rangle_1=\{\langle F^{\mathsf{sso}}(k^\mathsf{sso},x_i)\rangle_1\}_{i\in[n]}$ and $\langle X^\prime\rangle_2=\{\langle F^{\mathsf{sso}}(k^\mathsf{sso},x_i)\rangle_2\}_{i\in[n]}$, respectively.
\item $\mathcal{P}_2$ encodes $P \leftarrow \mathsf{Encode}(\{(y, F^{\mathsf{sso}}(k^\mathsf{sso},y))\mid y\in Y\})$, then sends $P$ to $\mathcal{P}_1$.
\item $\mathcal{P}_1$ decodes $t_i \leftarrow \mathsf{Decode}(P,x_i)$ for all $x_i \in X$.
\item $\mathcal{P}_1$ sets $q_{i,1}=\langle F^{\mathsf{sso}}(k^\mathsf{sso},x_i)\rangle_1 \oplus t_i$, and $\mathcal{P}_2$ sets $q_{i,2}=\langle F^{\mathsf{sso}}(k^\mathsf{sso},x_i)\rangle_2$.
\label{stepmqrpmt}
\item The parties invoke $\mathcal{F}_{\mathsf{EQ}}$ once on the ordered vectors $(q_{1,1},\ldots,q_{n,1})$ and $(q_{1,2},\ldots,q_{n,2})$. Party $\mathcal{P}_2$ receives $E=(e_1,\ldots,e_n)$.
\item $\mathcal{P}_1$ outputs $\langle X^\prime\rangle_1$, and $\mathcal{P}_2$ outputs $E$ and $\langle X^\prime\rangle_2$.
\end{enumerate}
\end{tcolorbox}
\caption{Our linear EMQRPMT protocol.}
\label{mqrpmt}
\end{figure}

\noindent\textbf{Correctness}. We demonstrate that for any honest execution, the intersection indicator $e_i = 1$ if and only if $x_i \in Y$.
\begin{itemize}[leftmargin=*, itemindent=0em,itemsep=0.0em]
  \item \textbf{Case 1: $x_i \in Y$}. According to the correctness property of OKVS, the decoded payload $t_i$ will exactly match the encoded value $F^{\mathsf{sso}}(k^{\mathsf{sso}}, x_i)$. By the definition of the SSOPRF, we have $\langle F^{\mathsf{sso}}(k^{\mathsf{sso}}, x_i) \rangle_1 \oplus \langle F^{\mathsf{sso}}(k^{\mathsf{sso}}, x_i) \rangle_2 = F^{\mathsf{sso}}(k^{\mathsf{sso}}, x_i)$. Substituting $t_i$ into $\mathcal{P}_1$'s equation yields: $q_{i,1} = \langle F^{\mathsf{sso}}(k^{\mathsf{sso}}, x_i) \rangle_1 \oplus F^{\mathsf{sso}}(k^{\mathsf{sso}}, x_i) = \langle F^{\mathsf{sso}}(k^{\mathsf{sso}}, x_i) \rangle_2 = q_{i,2}.$ Consequently, $\mathcal{F}_{\mathsf{EQ}}$ evaluates to equality, yielding $e_i = 1$.
  \item \textbf{Case 2: $x_i \notin Y$}. By the obliviousness and randomness properties of OKVS for non-input keys, the decoded value $t_i$ is indistinguishable from a uniformly random string. Therefore, $q_{i,1}$ equals $q_{i,2}$ with probability $\mathcal{O}(2^{-\mathsf{out2}})$. Otherwise, $e_i=0$.
These secret shares $\langle X^\prime \rangle_1$ and $\langle X^\prime \rangle_2$ are intentionally preserved as coordinate-binding values in the subsequent PSU construction.
\end{itemize}

Appendix~\ref{app:ssmqrpmt} gives the ESSMQRPMT, the secret-shared variant used to prevent during-execution leakage.

\subsection{Our PSU Construction}

We next show how to build PSU protocols from the EMQRPMT paradigm.

\noindent\textbf{Malicious-sender-secure PSU}. The primary challenge in securing PSU against a malicious sender in the standard one-way setting is preventing the mix-and-match attack, in which an adversary uses inconsistent inputs across different protocol phases. Our construction, shown in Figure~\ref{malpsu}, resolves this issue by leveraging the coordinate-aligned SSOPRF shares generated during the EMQRPMT phase.

\begin{figure}[htb]
\centering
\begin{tcolorbox}[
    colback=white,
    colframe=gray!60,
    arc=0mm,
    boxrule=0.5pt,
    left=6pt,
    right=6pt,
    top=4pt,
    bottom=4pt,
    sharp corners,
    width=\linewidth
]
\textbf{Input}: The sender $\mathcal{P}_1$ holds a private set $X$, and the receiver $\mathcal{P}_2$ holds a private set $Y$.\\
\textbf{Output}: The receiver $\mathcal{P}_2$ outputs the union $X \cup Y$.\\
\textbf{Common}: $F^\mathsf{o}: \{0,1\}^\kappa \times \{0,1\}^{\ell} \rightarrow \{0,1\}^{\mathsf{out1}}$, $F^\mathsf{sso}: \{0,1\}^{4\kappa} \times \{0,1\}^{\mathsf{out1}} \rightarrow \{0,1\}^{\mathsf{out2}}$, and the ideal functionalities $\mathcal{F}_{\mathsf{OPRF}}$, $\mathcal{F}_{\mathsf{SSOPRF}}$, $\mathcal{F}_{\mathsf{EQ}}$, and $\mathcal{F}_{\mathsf{OTE}}$.

\begin{enumerate}[leftmargin=*, itemindent=0em,itemsep=0.0em]
    \item $\mathcal{P}_1$ uniformly permutes its indexed input vector and uses this order throughout the protocol.
    \item Let $X=(x_1,\ldots,x_n)$. Party $\mathcal{P}_2$ acts as the OPRF sender with key $k^\mathsf{o}$, and $\mathcal{P}_1$ acts as the OPRF receiver with ordered input $X$. They invoke $\mathcal{F}_{\mathsf{OPRF}}$. Party $\mathcal{P}_1$ obtains $X^\prime=(F^\mathsf{o}(k^\mathsf{o},x_1),\ldots,F^\mathsf{o}(k^\mathsf{o},x_n))$, while $\mathcal{P}_2$ locally computes $Y^\prime=\{F^\mathsf{o}(k^\mathsf{o},y)\mid y\in Y\}$.

    \item Party $\mathcal{P}_2$ samples $k^{\mathsf{sso}} \leftarrow \{0,1\}^{4\kappa}$. The parties execute the first four steps of Figure~\ref{mqrpmt} on $X^\prime$ and $(Y^\prime,k^\mathsf{sso})$, then invoke $\mathcal{F}_{\mathsf{EQ}}$ on the resulting ordered comparison vectors. Party $\mathcal{P}_1$ retains $\{\langle F^{\mathsf{sso}}(k^\mathsf{sso},x^\prime_i)\rangle_1\}_{i\in[n]}$. Party $\mathcal{P}_2$ receives $E=(e_1,\ldots,e_n)$ and $\{\langle F^\mathsf{sso}(k^\mathsf{sso},x^\prime_i)\rangle_2\}_{i\in[n]}$.
    
    \item Let $X=(x_1,\ldots,x_n)$. $\mathcal{P}_1$ inputs the ordered batch $\{(x_i \| x_i^\prime \| \langle F^{\mathsf{sso}}(k^\mathsf{sso}, x^\prime_i) \rangle_1,\bot)\}_{i\in[n]}$, while $\mathcal{P}_2$ inputs $E$ to invoke the ideal functionality $\mathcal{F}_{\mathsf{OTE}}$. Party $\mathcal{P}_2$ ignores $\bot$ or malformed outputs, parses each remaining output at coordinate $i$ as $z_i\|z_i^\prime\|z_i^{\prime\prime}$, and computes $Z^* = \{ z_i \mid (F^{\mathsf{o}}(k^\mathsf{o}, z_i) = z_i') \text{ and } (z_i'' \oplus \langle F^\mathsf{sso}(k^{\mathsf{sso}}, x_i') \rangle_2 = F^{\mathsf{sso}}(k^{\mathsf{sso}}, z_i')) \}$.

    \item $\mathcal{P}_2$ outputs the union $X \cup Y = Y \cup Z^*$.
\end{enumerate}
\end{tcolorbox}
\caption{Our PSU against a malicious sender.}
\label{malpsu}
\end{figure}

The execution proceeds as follows. First, in the initial blinding phase, the parties invoke $\mathcal{F}_{\mathsf{OPRF}}$, where $\mathcal{P}_1$ obtains an ordered vector of pseudorandom tags $X^\prime$ corresponding to its input $X$, while $\mathcal{P}_2$ locally computes $Y^\prime$ using $k^\mathsf{o}$. This maps the raw items into a blinded domain, preventing $\mathcal{P}_1$ from forging valid tags or prematurely learning set differences. Next, the parties execute the SSOPRF and OKVS steps of EMQRPMT on $X^\prime$ and $Y^\prime$, followed by $\mathcal{F}_{\mathsf{EQ}}$. Party $\mathcal{P}_2$ obtains the intersection bit vector $E$, while both parties receive additive SSOPRF shares for the corresponding ordered queries. Finally, in the consistency-verified transfer phase, $\mathcal{P}_1$ acts as the OT sender and packs its original item $x_i$, the OPRF tag $x_i^\prime$, and its SSOPRF share into the message $m_{i,0}$. Party $\mathcal{P}_2$ uses $E$ as its choice bits to obtain the elements corresponding to $e_i=0$, namely, the set-difference elements. During local recovery, $\mathcal{P}_2$ checks that the OPRF tag matches the recovered plaintext element and that the received SSOPRF share, when XORed with its local share at the same coordinate, matches the expected PRF evaluation at the received tag. At a nonmember coordinate, this enforces consistency with the query fixed by SSOPRF except with negligible probability. At a member coordinate, an accepted substitution can recover only an item already contained in $Y$ and cannot change the union.

\noindent\textbf{Correctness}. For any element $x_i \in X$:
\begin{itemize}[leftmargin=*, itemindent=0em,itemsep=0.0em]
  \item \textbf{Case 1: $x_i \in X \setminus Y$}. The EMQRPMT yields $e_i = 0$, and thus $\mathcal{P}_2$ retrieves $m_{i,0} = (x_i \| x'_i \| \langle F^\mathsf{sso}(k^\mathsf{sso}, x'_i) \rangle_1)$ via $\mathcal{F}_{\mathsf{OTE}}$. The OPRF consistency check holds, and the SSOPRF shares reconstruct to $F^\mathsf{sso}(k^\mathsf{sso}, x'_i)$. Therefore, $x_i$ is correctly included in $Z^*$.

  \item \textbf{Case 2: $x_i \in X \cap Y$}. The EMQRPMT yields $e_i = 1$, so $\mathcal{P}_2$ retrieves $\bot$ and performs no recovery for this index. Since $x_i$ is already contained in $Y$, the final output $Y \cup Z^*$ still correctly represents the union.
\end{itemize}

\noindent\textbf{Preventing during-execution leakage}. As discussed in Section~\ref{secoverview}, to prevent during-execution leakage, we provide a strengthened variant of our protocol in Figure~\ref{malpsu1}. In this variant, standard EMQRPMT and OTE are replaced with ESSMQRPMT and EQOTE, so the intersection indicator vector $E$ remains in random Boolean shares $(\langle E\rangle_1,\langle E\rangle_2)$. Party $\mathcal{P}_2$'s share is uniformly random until EQOTE consumes both shares, so it learns no intersection indicator before the final transfer. This prevents during-execution leakage.

\begin{figure}[!t]
\centering
\begin{tcolorbox}[
    colback=white,
    colframe=gray!60,
    arc=0mm,
    boxrule=0.5pt,
    left=6pt,
    right=6pt,
    top=4pt,
    bottom=4pt,
    sharp corners,
    width=\linewidth,
    enhanced
]
\textbf{Input}: The sender $\mathcal{P}_1$ holds a private set $X$, and the receiver $\mathcal{P}_2$ holds a private set $Y$.\\
\textbf{Output}: The receiver $\mathcal{P}_2$ outputs the union $X \cup Y$.\\
\textbf{Common}: $F^\mathsf{o}: \{0,1\}^\kappa \times \{0,1\}^{\ell} \rightarrow \{0,1\}^{\mathsf{out1}}$, $F^\mathsf{sso}: \{0,1\}^{4\kappa} \times \{0,1\}^{\mathsf{out1}} \rightarrow \{0,1\}^{\mathsf{out2}}$, and the ideal functionalities $\mathcal{F}_{\mathsf{OPRF}}$, $\mathcal{F}_{\mathsf{SSOPRF}}$, $\mathcal{F}_{\mathsf{SSEQ}}$, and $\mathcal{F}_{\mathsf{EQOTE}}$.

\begin{enumerate}[leftmargin=*, itemindent=0em,itemsep=0.0em]
    \item $\mathcal{P}_1$ uniformly permutes its indexed input vector and uses this order throughout the protocol.
    \item Let $X=(x_1,\ldots,x_n)$. Party $\mathcal{P}_2$ acts as the OPRF sender with key $k^\mathsf{o}\in\{0,1\}^\kappa$, and $\mathcal{P}_1$ acts as the OPRF receiver with ordered input $X$. They invoke $\mathcal{F}_{\mathsf{OPRF}}$. Party $\mathcal{P}_1$ obtains $X^\prime=(F^\mathsf{o}(k^\mathsf{o},x_1),\ldots,F^\mathsf{o}(k^\mathsf{o},x_n))$, while $\mathcal{P}_2$ locally computes $Y^\prime=\{F^\mathsf{o}(k^\mathsf{o},y)\mid y\in Y\}$.

    \item Party $\mathcal{P}_2$ samples $k^{\mathsf{sso}} \leftarrow \{0,1\}^{4\kappa}$. The parties run the ESSMQRPMT protocol in Figure~\ref{ssmqrpmt} on $X^\prime$ and $(Y^\prime,k^\mathsf{sso})$. They receive $\langle E\rangle_1$ and $\langle E\rangle_2$ and their coordinate-aligned SSOPRF shares.
    
    \item Let $X=(x_1,\ldots,x_n)$. $\mathcal{P}_1$ inputs the ordered batch $\{(x_i \| x_i^\prime \| \langle F^\mathsf{sso}(k^\mathsf{sso},x^\prime_i)\rangle_1,\bot)\}_{i\in[n]}$ and $\langle E\rangle_1$, while $\mathcal{P}_2$ inputs $\langle E\rangle_2$ to invoke $\mathcal{F}_{\mathsf{EQOTE}}$. Party $\mathcal{P}_2$ ignores $\bot$ or malformed outputs, parses each remaining output at coordinate $i$ as $z_i\|z_i^\prime\|z_i^{\prime\prime}$, and computes
    $Z^*=\{z_i \mid F^\mathsf{o}(k^\mathsf{o},z_i)=z_i^\prime \text{ and } z_i^{\prime\prime}\oplus \langle F^\mathsf{sso}(k^\mathsf{sso},x^\prime_i)\rangle_2 = F^\mathsf{sso}(k^\mathsf{sso},z_i^\prime)\}$.

    \item $\mathcal{P}_2$ outputs the union $X \cup Y = Y \cup Z^*$.
\end{enumerate}
\end{tcolorbox}
\caption{Our PSU against a malicious sender while preventing during-execution leakage.}
\label{malpsu1}
\end{figure}

\noindent \textbf{PRF output length setting}. To ensure collision resistance, security against forgery by a malicious sender, and consistency in the simulation proof, we characterize the output lengths $\mathsf{out1}$ and $\mathsf{out2}$ of $F^\mathsf{o}$ and $F^\mathsf{sso}$. A conservative count of all OPRF queries and candidate plaintexts gives $\mathsf{out1} \ge 2\log_2(4n) + \lambda$, while $\kappa \le \mathsf{out2} \le 256$. Appendix~\ref{lengthset} gives the complete analysis.

\noindent\textbf{Semi-honest variant}. Appendix~\ref{semi-honest-construction} gives the protocol and its security proof. Figure~\ref{semipsu} omits the outer OPRF and uses the secret-shared membership bits directly in the transfer.

\begin{figure}[!t]
  \centering

  \subfloat[RTT (Malicious-sender)\label{rtt1}]{%
    \includegraphics[width=0.46\columnwidth]{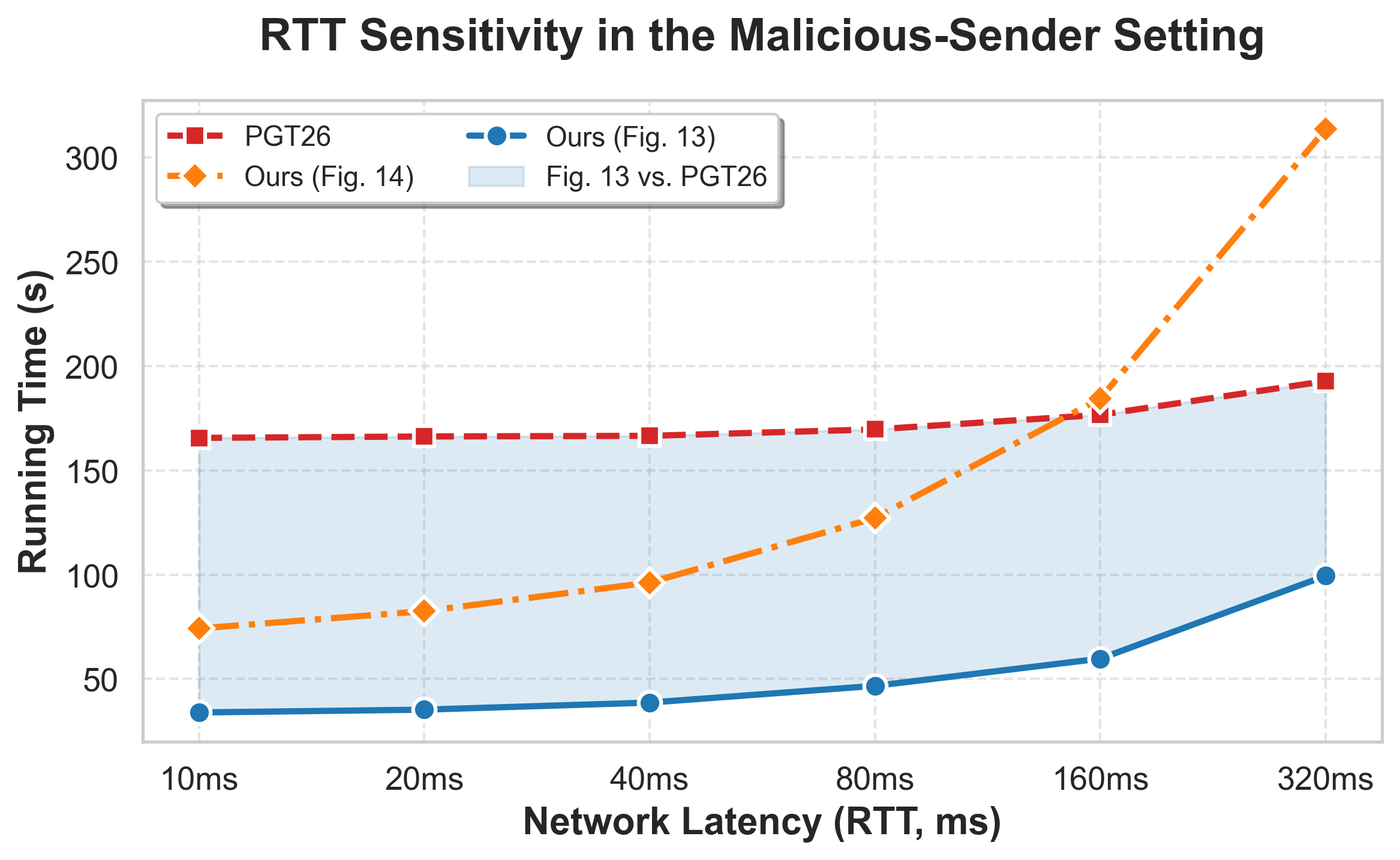}%
  }\hfill
  \subfloat[RTT (Semi-honest)\label{rtt2}]{%
    \includegraphics[width=0.46\columnwidth]{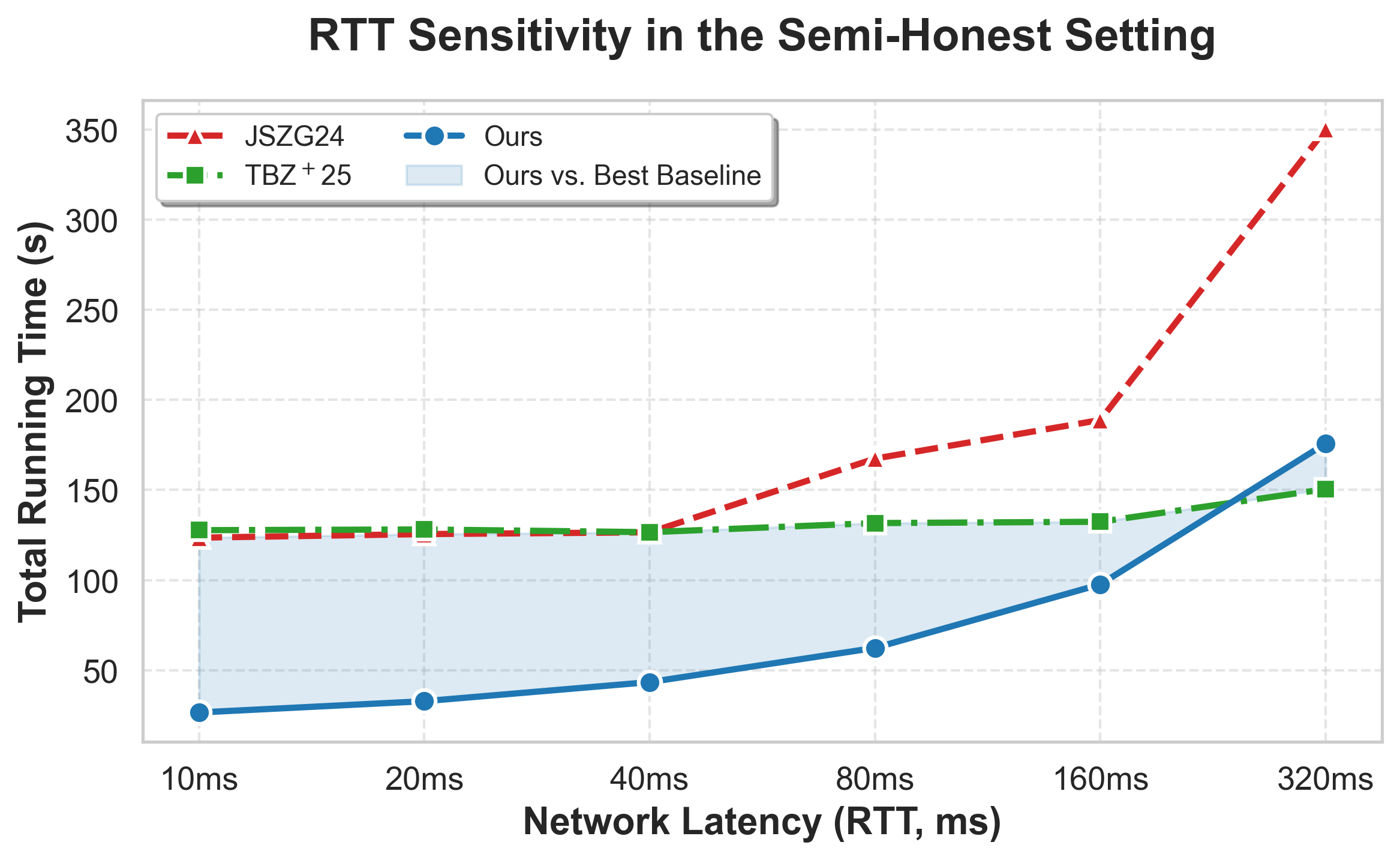}%
  }\\

  \subfloat[Bandwidth (Malicious-sender)\label{bd1}]{%
    \includegraphics[width=0.46\columnwidth]{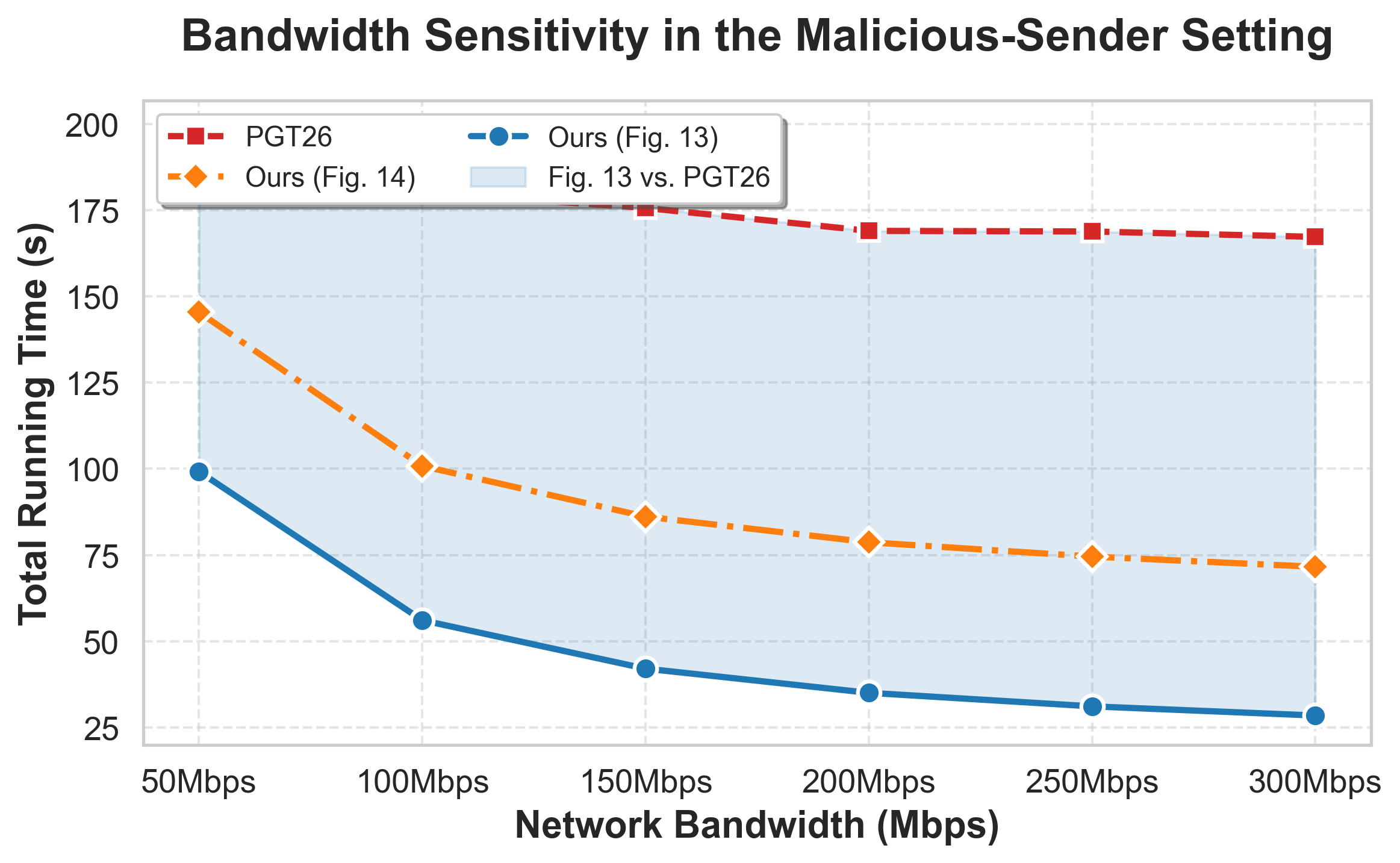}%
  }\hfill
  \subfloat[Bandwidth (Semi-honest)\label{bd2}]{%
    \includegraphics[width=0.46\columnwidth]{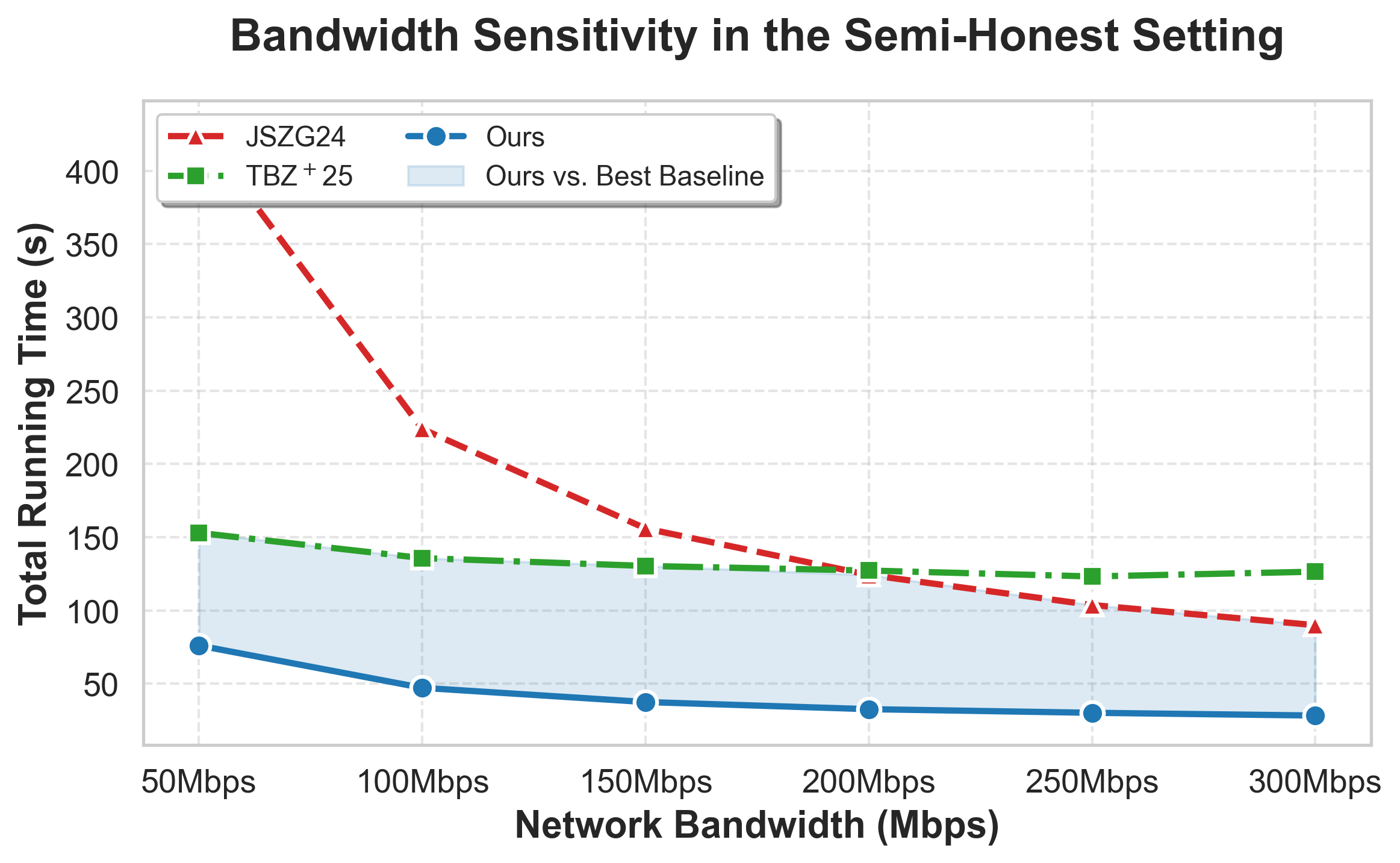}%
  }\\

  \subfloat[Loss (Malicious-sender)\label{loss1}]{%
    \includegraphics[width=0.46\columnwidth]{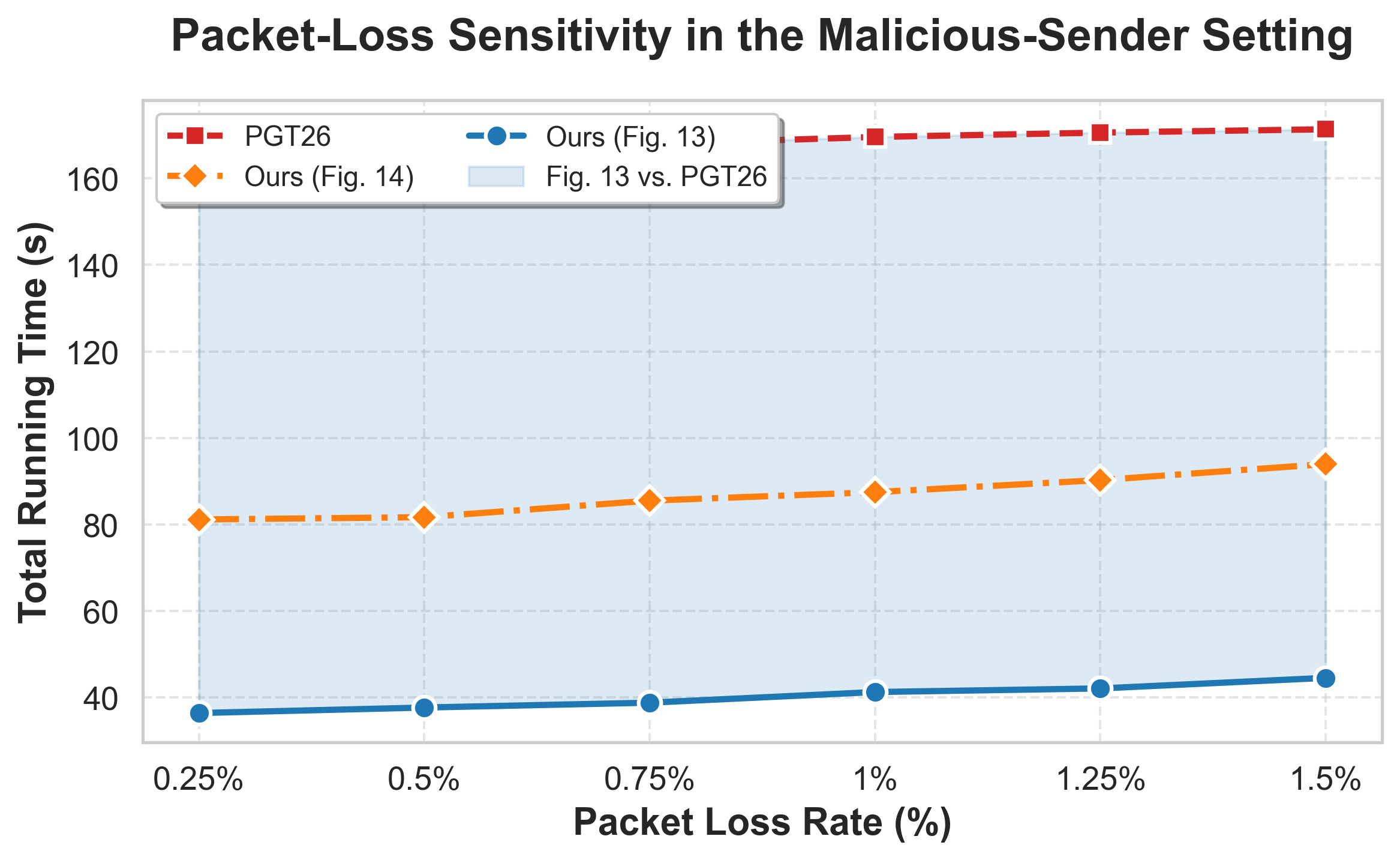}%
  }\hfill
  \subfloat[Loss (Semi-honest)\label{loss2}]{%
    \includegraphics[width=0.46\columnwidth]{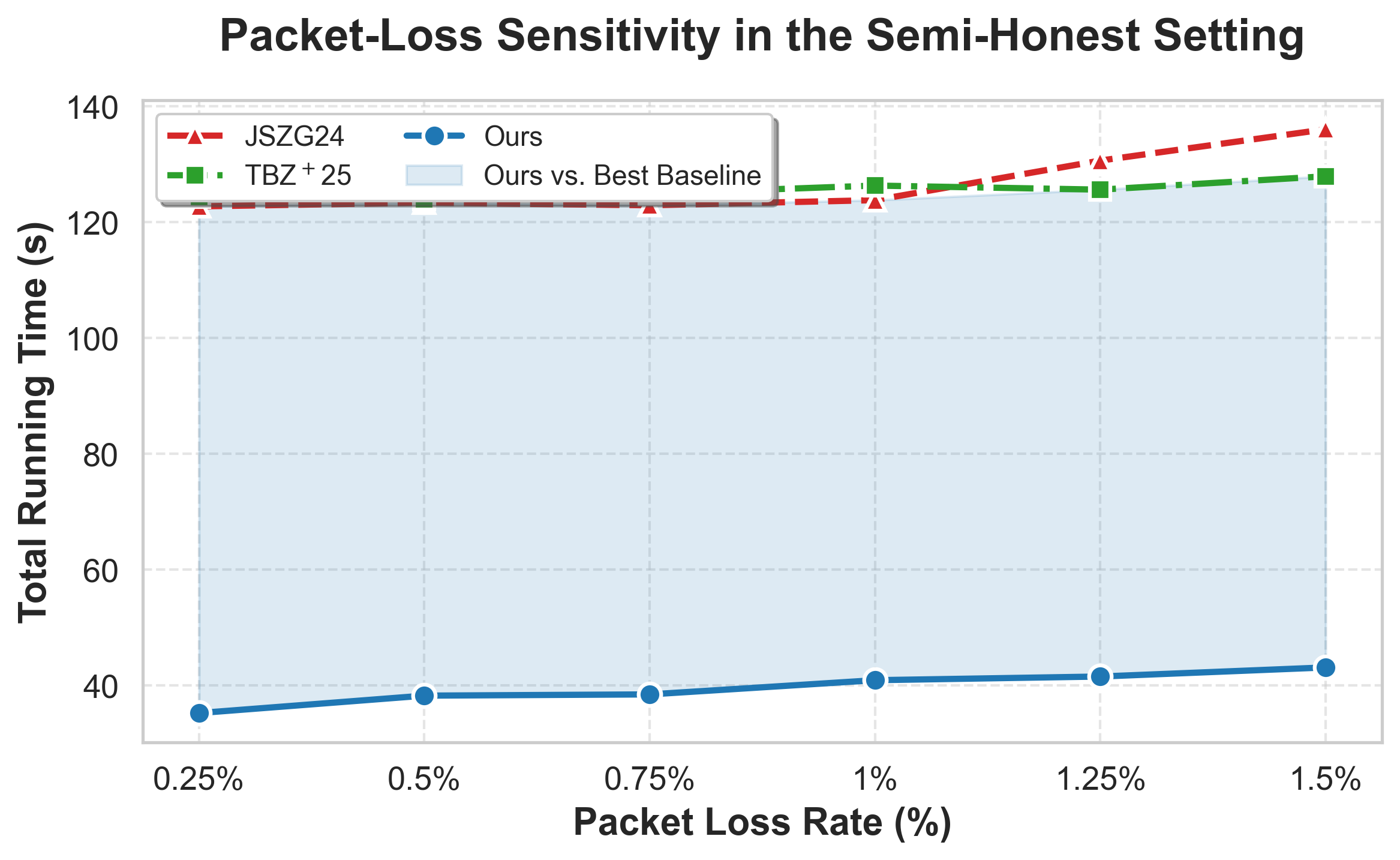}%
  }

  \caption{Performance under varying RTT, bandwidth, and packet loss for input size $2^{20}$. The malicious-sender plots compare Figures~\ref{malpsu} and~\ref{malpsu1} with PGT26~\cite{pgt26}; the semi-honest plots compare Figure~\ref{semipsu} with JSZG24~\cite{jszg24} and TBZ$^{+}$25~\cite{tbz25}.}
  \label{figres}
\end{figure}

\section{Experiments}

We evaluate our malicious-sender-secure and semi-honest PSU protocols against recent protocols~\cite{jszg24,cssw25,tbz25,pgt26} under several network conditions. The evaluation addresses three questions:
\begin{itemize}[leftmargin=*, itemindent=0em,itemsep=0.0em]
  \item \textbf{Q1}: Do our malicious-sender-secure protocols outperform PGT26~\cite{pgt26}? 
  \item \textbf{Q2}: Does our semi-honest protocol outperform existing semi-honest protocols~\cite{jszg24,cssw25,tbz25}? 
  \item \textbf{Q3}: Do these gains persist across different network settings?
\end{itemize}

\begin{table*}[!t]
\centering
\caption{Performance comparison under different network settings (normalized to PGT26 \cite{pgt26}). Values in \textbf{\color{poscolor}blue} indicate speedup, while \color{negcolor}red \normalcolor values indicate increased overhead. $^*$ and $^\dagger$ denote OKVS instantiated with RR22 \cite{rr22} and BPSY23 \cite{bpsy23}. The RTT is fixed at $20$ ms and the packet loss rate is set to zero.}
\label{full-performance}

\resizebox{\textwidth}{!}{
\begin{NiceTabular}{ll cc cc cc cc}[
  code-before = {
    \rowcolor{headerblue}{1,2}
    \rowcolors{3}{white}{rowgray}
  }
]
\toprule
\Block{2-1}{\textcolor{white}{\textbf{Input Size ($n$)}}} & \Block{2-1}{\textcolor{white}{\textbf{Protocols}}} & \Block{1-2}{\textcolor{white}{\textbf{LAN}}} & & \Block{1-2}{\textcolor{white}{\textbf{WAN (200 Mbps)}}} & & \Block{1-2}{\textcolor{white}{\textbf{WAN (100 Mbps)}}} & & \Block{1-2}{\textcolor{white}{\textbf{Communication}}} & \\
\cmidrule(lr){3-4} \cmidrule(lr){5-6} \cmidrule(lr){7-8} \cmidrule(lr){9-10}

& & \textcolor{white}{\textbf{Time (s)}} & \textcolor{white}{\textbf{Ratio}} & \textcolor{white}{\textbf{Time (s)}} & \textcolor{white}{\textbf{Ratio}} & \textcolor{white}{\textbf{Time (s)}} & \textcolor{white}{\textbf{Ratio}} & \textcolor{white}{\textbf{Com (MB)}} & \textcolor{white}{\textbf{Ratio}} \\
\midrule

\Block{5-1}{$2^{12}$} 
& PGT26 \cite{pgt26} & 0.60 & 1.00$\times$ & 1.00 & 1.00$\times$ & 1.03 & 1.00$\times$ & 1.14 & 1.00$\times$ \\
& Ours$^{*}$ (Fig. \ref{malpsu})        & 0.13 & \textbf{\color{poscolor}4.53$\times$} & 1.68 & \color{negcolor}0.60$\times$ & 1.81 & \color{negcolor}0.57$\times$ & 3.34 & \color{negcolor}0.34$\times$ \\
& Ours$^{*}$ (Fig. \ref{malpsu1})   & 0.27 & \textbf{\color{poscolor}2.23$\times$} & 2.16 & \color{negcolor}0.46$\times$ & 2.29 & \color{negcolor}0.45$\times$ & 3.27 & \color{negcolor}0.35$\times$ \\
& Ours$^\dagger$ (Fig. \ref{malpsu})   & 0.13 & \textbf{\color{poscolor}4.73$\times$} & 1.67 & \color{negcolor}0.60$\times$ & 1.82 & \color{negcolor}0.56$\times$ & 3.28 & \color{negcolor}0.35$\times$ \\
& Ours$^\dagger$ (Fig. \ref{malpsu1})  & 0.30 & \textbf{\color{poscolor}1.98$\times$} & 2.13 & \color{negcolor}0.47$\times$ & 2.25 & \color{negcolor}0.46$\times$ & 3.24 & \color{negcolor}0.35$\times$ \\
\midrule

\Block{5-1}{$2^{14}$} 
& PGT26 \cite{pgt26} & 2.34 & 1.00$\times$ & 2.91 & 1.00$\times$ & 3.09 & 1.00$\times$ & 4.52 & 1.00$\times$ \\
& Ours$^{*}$ (Fig. \ref{malpsu})        & 0.27 & \textbf{\color{poscolor}8.60$\times$} & 2.14 & \textbf{\color{poscolor}1.36$\times$} & 2.54 & \textbf{\color{poscolor}1.22$\times$} & 9.44 & \color{negcolor}0.48$\times$ \\
& Ours$^{*}$ (Fig. \ref{malpsu1})   & 0.84 & \textbf{\color{poscolor}2.80$\times$} & 3.17 & \color{negcolor}0.92$\times$ & 3.58 & \color{negcolor}0.86$\times$ & 9.62 & \color{negcolor}0.47$\times$ \\
& Ours$^\dagger$ (Fig. \ref{malpsu})    & 0.25 & \textbf{\color{poscolor}9.46$\times$} & 2.13 & \textbf{\color{poscolor}1.37$\times$} & 2.55 & \textbf{\color{poscolor}1.21$\times$} & 9.21 & \color{negcolor}0.49$\times$ \\
& Ours$^\dagger$ (Fig. \ref{malpsu1})  & 0.97 & \textbf{\color{poscolor}2.41$\times$} & 3.18 & \color{negcolor}0.92$\times$ & 3.60 & \color{negcolor}0.86$\times$ & 9.45 & \color{negcolor}0.48$\times$ \\
\midrule

\Block{5-1}{$2^{16}$} 
& PGT26 \cite{pgt26} & 9.26 & 1.00$\times$ & 10.28 & 1.00$\times$ & 10.97 & 1.00$\times$ & 18.01 & 1.00$\times$ \\
& Ours$^{*}$ (Fig. \ref{malpsu})        & 0.89 & \textbf{\color{poscolor}10.41$\times$} & 4.03 & \textbf{\color{poscolor}2.55$\times$} & 5.42 & \textbf{\color{poscolor}2.03$\times$} & 33.78 & \color{negcolor}0.53$\times$ \\
& Ours$^{*}$ (Fig. \ref{malpsu1})   & 2.88 & \textbf{\color{poscolor}3.22$\times$} & 7.02 & \textbf{\color{poscolor}1.46$\times$} & 8.39 & \textbf{\color{poscolor}1.31$\times$} & 34.80 & \color{negcolor}0.52$\times$ \\
& Ours$^\dagger$ (Fig. \ref{malpsu})    & 0.83 & \textbf{\color{poscolor}11.13$\times$} & 3.89 & \textbf{\color{poscolor}2.64$\times$} & 5.27 & \textbf{\color{poscolor}2.08$\times$} & 32.78 & \color{negcolor}0.55$\times$ \\
& Ours$^\dagger$ (Fig. \ref{malpsu1})  & 3.29 & \textbf{\color{poscolor}2.82$\times$} & 7.13 & \textbf{\color{poscolor}1.44$\times$} & 8.50 & \textbf{\color{poscolor}1.29$\times$} & 34.12 & \color{negcolor}0.53$\times$ \\
\midrule

\Block{5-1}{$2^{18}$} 
& PGT26 \cite{pgt26} & 37.73 & 1.00$\times$ & 40.13 & 1.00$\times$ & 43.45 & 1.00$\times$ & 72.02 & 1.00$\times$ \\
& Ours$^{*}$ (Fig. \ref{malpsu})        & 3.47 & \textbf{\color{poscolor}10.88$\times$} & 10.57 & \textbf{\color{poscolor}3.80$\times$} & 15.84 & \textbf{\color{poscolor}2.74$\times$} & 130.59 & \color{negcolor}0.55$\times$ \\
& Ours$^{*}$ (Fig. \ref{malpsu1})   & 10.09 & \textbf{\color{poscolor}3.74$\times$} & 21.41 & \textbf{\color{poscolor}1.87$\times$} & 26.88 & \textbf{\color{poscolor}1.62$\times$} & 135.03 & \color{negcolor}0.53$\times$ \\
& Ours$^\dagger$ (Fig. \ref{malpsu})    & 3.09 & \textbf{\color{poscolor}12.20$\times$} & 10.04 & \textbf{\color{poscolor}4.00$\times$} & 15.19 & \textbf{\color{poscolor}2.86$\times$} & 126.88 & \color{negcolor}0.57$\times$ \\
& Ours$^\dagger$ (Fig. \ref{malpsu1})  & 11.76 & \textbf{\color{poscolor}3.21$\times$} & 22.24 & \textbf{\color{poscolor}1.80$\times$} & 27.63 & \textbf{\color{poscolor}1.57$\times$} & 132.61 & \color{negcolor}0.54$\times$ \\
\midrule

\Block{5-1}{$2^{20}$} 
& PGT26 \cite{pgt26} & 155.48 & 1.00$\times$ & 165.05 & 1.00$\times$ & 175.91 & 1.00$\times$ & 288.02 & 1.00$\times$ \\
& Ours$^{*}$ (Fig. \ref{malpsu})        & 13.05 & \textbf{\color{poscolor}11.92$\times$} & 35.00 & \textbf{\color{poscolor}4.72$\times$} & 56.21 & \textbf{\color{poscolor}3.13$\times$} & 518.02 & \color{negcolor}0.56$\times$ \\
& Ours$^{*}$ (Fig. \ref{malpsu1})  & 40.27 & \textbf{\color{poscolor}3.86$\times$} & 79.56 & \textbf{\color{poscolor}2.07$\times$} & 104.49 & \textbf{\color{poscolor}1.68$\times$} & 536.14 & \color{negcolor}0.54$\times$ \\
& Ours$^\dagger$ (Fig. \ref{malpsu})    & 13.27 & \textbf{\color{poscolor}11.72$\times$} & 35.03 & \textbf{\color{poscolor}4.71$\times$} & 56.04 & \textbf{\color{poscolor}3.14$\times$} & 503.10 & \color{negcolor}0.57$\times$ \\
& Ours$^\dagger$ (Fig. \ref{malpsu1})  & 46.66 & \textbf{\color{poscolor}3.33$\times$} & 82.47 & \textbf{\color{poscolor}2.00$\times$} & 104.16 & \textbf{\color{poscolor}1.69$\times$} & 526.46 & \color{negcolor}0.55$\times$ \\
\bottomrule
\end{NiceTabular}
}
\end{table*}

\begin{table*}[!t]
\centering
\caption{Performance comparison with multiple baselines under different network settings (normalized to TBZ$^+$25 \cite{tbz25}). Values in \textbf{\color{poscolor}blue} indicate speedup, while \color{negcolor}red \normalcolor indicate increased overhead. $^*$ and $^\dagger$ denote OKVS instantiated with RR22 \cite{rr22} and BPSY23 \cite{bpsy23}. ``$-$'' indicates that the corresponding experiment either terminated due to a segmentation fault or exceeded the memory limit. The RTT is fixed at $20$ ms and the packet loss rate is set to zero.}
\label{tbz-baseline-comparison}

\resizebox{\textwidth}{!}{
\begin{NiceTabular}{ll cc cc cc cc}[
  code-before = {
    \rowcolor{headerblue}{1,2}
    \rowcolors{3}{white}{rowgray}
  }
]
\toprule
\Block{2-1}{\textcolor{white}{\textbf{Input Size ($n$)}}} & \Block{2-1}{\textcolor{white}{\textbf{Protocols}}} & \Block{1-2}{\textcolor{white}{\textbf{LAN}}} & & \Block{1-2}{\textcolor{white}{\textbf{WAN (200 Mbps)}}} & & \Block{1-2}{\textcolor{white}{\textbf{WAN (100 Mbps)}}} & & \Block{1-2}{\textcolor{white}{\textbf{Communication}}} & \\
\cmidrule(lr){3-4} \cmidrule(lr){5-6} \cmidrule(lr){7-8} \cmidrule(lr){9-10}

& & \textcolor{white}{\textbf{Time (s)}} & \textcolor{white}{\textbf{Ratio}} & \textcolor{white}{\textbf{Time (s)}} & \textcolor{white}{\textbf{Ratio}} & \textcolor{white}{\textbf{Time (s)}} & \textcolor{white}{\textbf{Ratio}} & \textcolor{white}{\textbf{Com (MB)}} & \textcolor{white}{\textbf{Ratio}} \\
\midrule

\Block{5-1}{$2^{12}$} 
& TBZ$^+$25 \cite{tbz25} & 0.76 & 1.00$\times$ & 1.24 & 1.00$\times$ & 1.28 & 1.00$\times$ & 1.71 & 1.00$\times$ \\
& JSZG24 \cite{jszg24}    & 1.10 & \color{negcolor}0.69$\times$ & 2.60 & \color{negcolor}0.48$\times$ & 2.92 & \color{negcolor}0.44$\times$ & 8.60 & \color{negcolor}0.20$\times$ \\
& CSSW25 \cite{cssw25}   & 0.91 & \color{negcolor}0.84$\times$ & 2.73 & \color{negcolor}0.45$\times$ & 2.74 & \color{negcolor}0.47$\times$ & 1.89 & \color{negcolor}0.91$\times$ \\
& Ours$^*$ (Fig. \ref{semipsu})    & 0.09 & \textbf{\color{poscolor}8.92$\times$} & 0.89 & \textbf{\color{poscolor}1.40$\times$} & 0.95 & \textbf{\color{poscolor}1.35$\times$} & 1.57 & \textbf{\color{poscolor}1.09$\times$} \\
& Ours$^\dagger$ (Fig. \ref{semipsu}) & 0.09 & \textbf{\color{poscolor}8.74$\times$} & 0.87 & \textbf{\color{poscolor}1.42$\times$} & 0.91 & \textbf{\color{poscolor}1.41$\times$} & 1.55 & \textbf{\color{poscolor}1.10$\times$} \\
\midrule

\Block{5-1}{$2^{14}$} 
& TBZ$^+$25 \cite{tbz25} & 2.04 & 1.00$\times$ & 2.71 & 1.00$\times$ & 2.86 & 1.00$\times$ & 4.76 & 1.00$\times$ \\
& JSZG24 \cite{jszg24}    & 1.29 & \textbf{\color{poscolor}1.58$\times$} & 3.94 & \color{negcolor}0.69$\times$ & 5.33 & \color{negcolor}0.54$\times$ & 32.92 & \color{negcolor}0.14$\times$ \\
& CSSW25 \cite{cssw25}    & 1.67 & \textbf{\color{poscolor}1.22$\times$} & 3.34 & \color{negcolor}0.81$\times$ & 3.53 & \color{negcolor}0.81$\times$ & 4.95 & \color{negcolor}0.96$\times$ \\
& Ours$^*$ (Fig. \ref{semipsu})    & 0.22 & \textbf{\color{poscolor}9.29$\times$} & 1.28 & \textbf{\color{poscolor}2.12$\times$} & 1.45 & \textbf{\color{poscolor}1.97$\times$} & 5.71 & \color{negcolor}0.83$\times$ \\
& Ours$^\dagger$ (Fig. \ref{semipsu}) & 0.22 & \textbf{\color{poscolor}9.27$\times$} & 1.28 & \textbf{\color{poscolor}2.12$\times$} & 1.44 & \textbf{\color{poscolor}1.99$\times$} & 5.60 & \color{negcolor}0.85$\times$ \\
\midrule

\Block{5-1}{$2^{16}$} 
& TBZ$^+$25 \cite{tbz25} & 7.08 & 1.00$\times$ & 8.41 & 1.00$\times$ & 8.87 & 1.00$\times$ & 16.75 & 1.00$\times$ \\
& JSZG24 \cite{jszg24}    & 2.31 & \textbf{\color{poscolor}3.06$\times$} & 9.30 & \color{negcolor}0.90$\times$ & 15.03 & \color{negcolor}0.59$\times$ & 137.42 & \color{negcolor}0.12$\times$ \\
& CSSW25 \cite{cssw25}    & 5.75 & \textbf{\color{poscolor}1.23$\times$} & 6.75 & \textbf{\color{poscolor}1.25$\times$} & 7.54 & \textbf{\color{poscolor}1.18$\times$} & 16.04 & \textbf{\color{poscolor}1.04$\times$} \\
& Ours$^*$ (Fig. \ref{semipsu})    & 0.69 & \textbf{\color{poscolor}10.27$\times$} & 2.92 & \textbf{\color{poscolor}2.89$\times$} & 3.75 & \textbf{\color{poscolor}2.37$\times$} & 22.15 & \color{negcolor}0.76$\times$ \\
& Ours$^\dagger$ (Fig. \ref{semipsu}) & 0.69 & \textbf{\color{poscolor}10.26$\times$} & 2.87 & \textbf{\color{poscolor}2.93$\times$} & 3.69 & \textbf{\color{poscolor}2.41$\times$} & 21.78 & \color{negcolor}0.77$\times$ \\
\midrule

\Block{5-1}{$2^{18}$} 
& TBZ$^+$25 \cite{tbz25} & 27.97 & 1.00$\times$ & 30.78 & 1.00$\times$ & 33.99 & 1.00$\times$ & 65.42 & 1.00$\times$ \\
& JSZG24 \cite{jszg24}    & 7.45 & \textbf{\color{poscolor}3.75$\times$} & 31.69 & \color{negcolor}0.97$\times$ & 54.87 & \color{negcolor}0.62$\times$ & 577.73 & \color{negcolor}0.11$\times$ \\
& CSSW25 \cite{cssw25}    & 33.64 & \color{negcolor}0.83$\times$ & 35.39 & \color{negcolor}0.87$\times$ & 37.31 & \color{negcolor}0.91$\times$ & 62.23 & \textbf{\color{poscolor}1.05$\times$} \\
& Ours$^*$ (Fig. \ref{semipsu})    & 2.61 & \textbf{\color{poscolor}10.73$\times$} & 9.07 & \textbf{\color{poscolor}3.40$\times$} & 12.50 & \textbf{\color{poscolor}2.72$\times$} & 87.61 & \color{negcolor}0.75$\times$ \\
& Ours$^\dagger$ (Fig. \ref{semipsu}) & 2.66 & \textbf{\color{poscolor}10.50$\times$} & 8.95 & \textbf{\color{poscolor}3.44$\times$} & 12.46 & \textbf{\color{poscolor}2.73$\times$} & 86.48 & \color{negcolor}0.76$\times$ \\
\midrule

\Block{5-1}{$2^{20}$} 
& TBZ$^+$25 \cite{tbz25} & 118.41 & 1.00$\times$ & 123.83 & 1.00$\times$ & 134.06 & 1.00$\times$ & 262.96 & 1.00$\times$ \\
& JSZG24 \cite{jszg24}    & 43.01  & \textbf{\color{poscolor}2.75$\times$} & 124.46 & \color{negcolor}0.99$\times$ & 227.16 & \color{negcolor}0.59$\times$ & 2430.47 & \color{negcolor}0.11$\times$ \\
& CSSW25 \cite{cssw25}    & -- & -- & -- & -- & -- & -- & -- & -- \\
& Ours$^*$ (Fig. \ref{semipsu})    & 10.33  & \textbf{\color{poscolor}11.47$\times$} & 33.16  & \textbf{\color{poscolor}3.73$\times$} & 47.58  & \textbf{\color{poscolor}2.82$\times$} & 349.72 & \color{negcolor}0.75$\times$ \\
& Ours$^\dagger$ (Fig. \ref{semipsu}) & 10.39  & \textbf{\color{poscolor}11.40$\times$} & 33.25  & \textbf{\color{poscolor}3.72$\times$} & 47.34  & \textbf{\color{poscolor}2.83$\times$} & 345.28 & \color{negcolor}0.76$\times$ \\
\bottomrule
\end{NiceTabular}
}
\end{table*}

We implemented the protocols in C++. The code is available at \url{https://github.com/ShallMate/maliciousPSU}. Experiments ran on a laptop with Ubuntu 20.04, 16 GB of RAM, and an 11th Gen Intel(R) Core(TM) i7-1165G7 CPU at 2.80 GHz. Each party used one CPU core. We set $\kappa=128$, $\lambda=40$, and both $\mathsf{out1}$ and $\mathsf{out2}$ to $128$ bits. Equality and OTE messages are processed in batches of $2^{15}$ items. The outer OPRF instantiation follows RR22~\cite{rr22}, while indexed EQ uses \cite{rs21}. SSEQ directly compares the $\mathsf{out2}$-bit values using one-sided authenticated GMW following TinyOT~\cite{nnob12}. The SSOPRF implementation uses the APRR24~\cite{aprr24} evaluator augmented with the one-sided authenticated-correlation and cut-and-choose checks of ABHNS26~\cite{abbk26}. Appendix~\ref{secssoprf} gives the full construction. The OTE implementation follows RRT23~\cite{rrt23} with Silent OT and supports both security settings. We report results with the RR22~\cite{rr22} and BPSY23~\cite{bpsy23} OKVS constructions to separate the effect of this design choice. Network conditions are emulated with \texttt{tc}. Appendix~\ref{evamqrpmt} reports the EMQRPMT and ESSMQRPMT results. We do not compare with Piske and Trieu~\cite{pt26}, which studies the two-sided PSU setting rather than the one-sided setting considered here.

\subsection{Malicious-Sender PSU Performance}

Table~\ref{full-performance} compares our two malicious-sender-secure protocols (Figures~\ref{malpsu} and~\ref{malpsu1}) with PGT26~\cite{pgt26} for $n \in \{2^{12},2^{14},2^{16},2^{18},2^{20}\}$. Figure~\ref{malpsu} is our primary protocol. At $n=2^{20}$ in LAN, its RR22 instantiation takes $13.05$ seconds, compared with $155.48$ seconds for PGT26, yielding an $11.92\times$ speedup. Its peak LAN speedup is $12.20\times$ at $n=2^{18}$ with BPSY23. It outperforms PGT26 at every tested LAN size and in both WAN settings from $n=2^{14}$, with peak WAN speedups of $4.72\times$ at $200$ Mbps and $3.14\times$ at $100$ Mbps. The leakage-resistant RR22 and BPSY23 variants take $40.27$ and $46.66$ seconds at $n=2^{20}$ in LAN, corresponding to $3.86\times$ and $3.33\times$ speedups, and outperform PGT26 in all three LAN and WAN settings from $n=2^{16}$.

The open-output construction uses indexed EQ followed by OTE. The leakage-resistant construction uses authenticated GMW SSEQ, passes the resulting shares to EQOTE, and prevents equality leakage during execution. The SSEQ computation accounts for its higher running time. The choice between the RR22~\cite{rr22} and BPSY23~\cite{bpsy23} OKVS constructions has a modest effect on running time. BPSY23 has an approximately $0.2$ lower redundancy rate and reduces communication by up to $14.92$ MB at $n=2^{20}$.

Thus, the primary protocol leads PGT26 across all tested LAN sizes and from $n=2^{14}$ in both WAN settings; the leakage-resistant variant leads across all three settings from $n=2^{16}$.

\subsection{Semi-Honest PSU Performance}

Table~\ref{tbz-baseline-comparison} compares the semi-honest construction in Figure~\ref{semipsu} with JSZG24, CSSW25, and TBZ$^{+}$25~\cite{jszg24,cssw25,tbz25}. Against TBZ$^{+}$25, its LAN speedup ranges from $8.74\times$ to $11.47\times$ over all tested sizes. At $n=2^{20}$, the two OKVS variants take $10.33$ and $10.39$ seconds, compared with $118.41$ seconds for TBZ$^{+}$25. The comparison with the other baselines reveals different bottlenecks. JSZG24 remains competitive in LAN but communicates $2.4$ GB at this size, causing its communication cost to dominate in bandwidth-limited WAN settings. CSSW25 communicates less on smaller inputs but does not complete the $n=2^{20}$ case because of an out-of-memory error or segmentation fault. By contrast, both of our variants complete every evaluated input size and communicate about $345$--$350$ MB at $n=2^{20}$. Although this is more than TBZ$^{+}$25, the substantially lower computation cost more than compensates for the additional communication. The peak WAN speedups reach $3.73\times$ at $200$ Mbps and $2.83\times$ at $100$ Mbps.

These results answer \textbf{Q2}: the semi-honest construction is faster than all three baselines at every tested size in all three LAN and WAN settings.

\subsection{Performance Under Varying Network Conditions}

For \textbf{Q3}, we vary bandwidth, RTT, and packet loss while comparing with prior protocols~\cite{jszg24,tbz25,pgt26}. When one parameter varies, the others remain at $200$ Mbps bandwidth, $20$ ms RTT, and $0\%$ packet loss.

Figure~\ref{figres} reports the results for $n=2^{20}$ under the tested RTT, bandwidth, and packet-loss settings. The malicious-sender plots include both the primary protocol in Figure~\ref{malpsu} and the leakage-resistant protocol in Figure~\ref{malpsu1}. The light-blue region marks the absolute running-time reduction of the primary protocol relative to PGT26 in these plots and that of our semi-honest protocol relative to the best baseline in the remaining plots.

In the malicious-sender setting, the primary protocol outperforms PGT26~\cite{pgt26} at every tested point. Its speedups range from $2.00\times$ to $5.89\times$ across the bandwidth sweep, from $3.85\times$ to $4.60\times$ across the packet-loss sweep, and from $1.94\times$ to $4.87\times$ across the RTT sweep. Even at an RTT of $320$ ms, it takes $99.46$ seconds, compared with $192.72$ seconds for PGT26. The leakage-resistant protocol achieves speedups of $1.36\times$--$2.34\times$ across bandwidth and $1.82\times$--$2.07\times$ across packet loss, and remains faster through an RTT of $80$ ms (Figures~\ref{rtt1}, \ref{bd1}, and~\ref{loss1}).

In the semi-honest setting, our protocol is $2.01$--$3.80\times$ faster than the best baseline over the bandwidth sweep and $2.97$--$3.48\times$ faster over the packet-loss sweep (Figures~\ref{bd2} and~\ref{loss2}). Its RTT speedup decreases from $4.65\times$ at $10$ ms to $1.36\times$ at $160$ ms. At $320$ ms, our protocol takes $175.79$ seconds and TBZ$^{+}$25 takes $150.47$ seconds (Figure~\ref{rtt2}).

The primary malicious-sender protocol therefore leads across every tested network condition. The RTT sweeps also show the cost of the additional authenticated GMW rounds in the leakage-resistant and semi-honest protocols, answering \textbf{Q3}.

\section{Discussion}

\noindent\textbf{Relaxed functionality.} The functionality in Figure~\ref{psu_functionality} outputs $Y\cup X_{\mathsf{eff}}$, where $|Y|=n$ and the malicious sender's effective set satisfies $|X_{\mathsf{eff}}|\le n$. In particular, the sender can omit an item outside $Y$ without replacing it. Gordon et al.~\cite{ghll22} adopt the same size bound, as do Pu et al.~\cite{pgt26} in the one-way protocol we evaluate in Table~\ref{full-performance}. Pu et al. also give a separate exact-size protocol in Appendix~F of their full version. In our construction, simply aborting on a malformed tuple would leak whether the receiver selected that OT branch. Enforcing exact size would instead require the sender to commit to $n$ items and use maliciously secure two-party computation to check their distinctness and bind each valid item to its membership test and transfer, even at positions hidden by OT.

\noindent\textbf{PRF instantiation.} Our SSOPRF uses the reversed many-to-one construction of~\cite{aprr24}. At $\kappa=128$, it encodes the input as $G(x\|1)$, applies a 512-bit binary key coordinatewise, and maps 256 ternary coordinates to a 128-bit binary output, as detailed in Appendix~\ref{secssoprf}. Known cryptanalytic results do not apply to this binary-key, encoded-input PRF with both binary and ternary layers. Specifically, the \emph{Zeroed Out} attack~\cite{ar25} targets one-to-one parameters, and the circuit attack of Chen et al.~\cite{cjl26} concerns $\mathrm{NC}^0[p]$ for a single prime $p$. Sidem and Wang~\cite{sw25} target the standard weak PRF in their many-to-one key recovery and assume ternary keys in their analysis of the reversed weak PRF.

Shin et al.~\cite{skhl26} recover the key of the OPRF~\cite{abbk26} from two queries by exploiting a shift that commutes with key multiplication over a binary extension field. Although our SSOPRF uses the authenticated correlations and cut-and-choose checks of~\cite{abbk26}, its evaluator computes the coordinatewise product $k\odot G(x\|1)$. Since this evaluation lacks the field-shift identity required by the attack, the two-query key recovery does not apply to our instantiation. 

\section{Conclusion}

We present the first malicious-sender-secure one-way PSU protocol with linear computation and communication using symmetric-key techniques and base OTs. Coordinate-bound state links membership testing, indexed equality, and transfer, enabling extraction without proof-enforced consistency and supporting leakage-resistant and semi-honest variants. Experiments demonstrate that our protocols outperform prior malicious-sender and semi-honest PSU protocols.

\section*{Acknowledgments}

We thank the anonymous reviewers for their thorough reading and insightful comments. Guowei Ling would also like to thank Prof.~Huaxiong Wang at Nanyang Technological University for his care and support during his research visit.
This work was supported by the National Natural Science Foundation of China (Grant Nos.~62672305, 62602412, and 62441227).

\section*{Ethical Considerations}

The experiments use only synthetic random inputs and involve no human subjects, personal data, or sensitive datasets. PSU enables privacy-preserving data collaboration but may also conceal illicit data sharing. Our analysis covers protocol-level security in the stated models; deployments must separately address implementation leakage such as timing and power side channels.

\section*{Open Science}

The implementation and reproduction instructions are available in the anonymized repository below.

\noindent\url{https://zenodo.org/records/24815467}

The README explains how to build the programs and run each experiment three times. Results are saved under \texttt{results/}, and rerunning with the same output directory resumes an interrupted run.

\bibliographystyle{plainurl}
\bibliography{paper}

\appendix

\section{OT Preliminaries}
\label{sec:ot-preliminaries}

In batched OT~\cite{r05,iknp03,kos15,rrt23}, $\mathcal{P}_1$ supplies $n$ message pairs $(m_{i,0},m_{i,1})$. With $\mathcal{F}_{\mathsf{OTE}}$, $\mathcal{P}_2$ supplies the choice bits $e_i$ and receives $(m_{i,e_i})_{i\in[n]}$. With $\mathcal{F}_{\mathsf{EQOTE}}$, each party supplies its Boolean shares of the choices, and $\mathcal{P}_2$ receives the same messages for $e_i=\langle e_i\rangle_1\oplus\langle e_i\rangle_2$. Only $\mathcal{P}_2$ receives an output.

\section{EMQRPMT and ESSMQRPMT}
\label{app:ssmqrpmt}

\begin{figure}[htb]
\centering
\begin{tcolorbox}[
    colback=white,
    colframe=gray!60,
    arc=0mm,
    boxrule=0.5pt,
    left=6pt,
    right=6pt,
    top=4pt,
    bottom=4pt,
    sharp corners,
    width=\linewidth,
    enhanced
]
\textbf{Inputs.} $\mathcal{P}_1$ holds $X=(x_1,\ldots,x_n)$, and $\mathcal{P}_2$ holds $Y$ and the SSOPRF key $k^\mathsf{sso}$.\\
\textbf{Outputs.} The parties receive XOR shares of $E=([x_i\in Y])_{i\in[n]}$ and $X^\prime=(F^\mathsf{sso}(k^\mathsf{sso},x_i))_{i\in[n]}$.\\
\textbf{Common parameters.} The PRF and OKVS are as in Figure~\ref{mqrpmt}.
\begin{enumerate}[leftmargin=*, itemindent=0em,itemsep=0.0em]
\item Run Steps~1--\ref{stepmqrpmt} of Figure~\ref{mqrpmt} to obtain the SSOPRF shares and comparison inputs.
\item Invoke $\mathcal{F}_{\mathsf{SSEQ}}$ on the two comparison vectors in order. Each party outputs its share of $E$ together with its share of $X^\prime$.
\end{enumerate}
\end{tcolorbox}
\caption{Our linear ESSMQRPMT protocol.}
\label{ssmqrpmt}
\end{figure}

\noindent\textbf{Malicious sender.} In the ideal SSOPRF and SSEQ hybrid, the simulator submits the sender's ordered SSOPRF queries to $\mathcal{F}_{\mathsf{ESSMQRPMT}}$. It delivers the resulting shares $(s_{1,i})_{i\in[n]}$ and then the encoding $P$ to the sender. Given the sender's effective SSEQ input $a_i$ at coordinate $i$, it marks $i$ exactly when $a_i\ne s_{1,i}\oplus\mathsf{Decode}(P,x_i)$. It forwards aborts, including malformed comparison batches, and returns the ideal Boolean share to the sender on successful completion of SSEQ.

For $x_i\in Y$, OKVS correctness gives $\mathsf{Decode}(P,x_i)=F^\mathsf{sso}(k^\mathsf{sso},x_i)=s_{1,i}\oplus s_{2,i}$. Thus the simulated transcript satisfies the same equation with the honest receiver's output, and suppression occurs exactly when the real comparison fails. For $x_i\notin Y$, a real match requires $a_i=s_{1,i}\oplus F^\mathsf{sso}(k^\mathsf{sso},x_i)$. To bound this event, replace the fresh PRF by a random function $R$. The queries are fixed before $P$ is sent. The encoding depends only on $R$ evaluated on $Y$ and on fresh coins, so $R(x_i)$ is uniform given $P$ and all sender shares when $a_i$ is chosen. A union bound over the batch gives at most $n2^{-\mathsf{out2}}+\operatorname{negl}(\kappa)$ for any nonmember match, including repeated queries. This bound also applies to open-output EQ in Figure~\ref{mqrpmt}. Coupling the key, encoder coins and share masks makes the sender's view and the honest receiver's outputs agree jointly outside encoding failure and these false matches.

\noindent\textbf{Semi-honest receiver.} Given $Y$, $k^\mathsf{sso}$ and its ideal outputs, the simulator runs the receiver's encoder with fresh coins. It uses $(s_{2,i})_{i\in[n]}$ for the SSOPRF outputs and SSEQ inputs, and $\langle E\rangle_2$ for the SSEQ output. With the same coins and masks in both executions, this view agrees jointly with the honest sender's outputs except on the same events. Encoding failure has probability at most $2^{-\lambda}$.

\noindent\textbf{Use in PSU.} In Appendix~\ref{proofpsusec}, the receiver's tuple checks first give $Y\cup Z^*=Y\cup X_{\mathsf{eff}}$ with the real encoding, outside the events in Appendix~\ref{lengthset}. The receiver outputs this union. The extraction rule computes $X_{\mathsf{eff}}$ from the recorded queries, sender shares, transfer inputs and outer OPRF key. PRF security now lets us replace the encoded values at the distinct receiver tags by independent uniform values. By OKVS obliviousness, the simulator can encode such values at $n$ fixed distinct keys. It samples uniform sender shares and applies the same extraction rule to the resulting transcript. Appendix~\ref{lengthset} already counts the encoding and comparison errors. In Figures~\ref{semipsu} and~\ref{pso}, the parties discard the SSOPRF shares and use only the membership bits or their shares. The same replacement therefore simulates the encoding seen by a semi-honest sender in those protocols.

\section{Semi-Honest PSU Construction}
\label{semi-honest-construction}

Figure~\ref{semipsu} passes the membership shares directly to EQOTE and discards the SSOPRF shares.

\begin{figure}[htb]
\centering
\begin{tcolorbox}[
    colback=white,
    colframe=gray!60,
    arc=0mm,
    boxrule=0.5pt,
    left=10pt,
    right=10pt,
    top=8pt,
    bottom=8pt,
    sharp corners,
    width=0.95\linewidth,
    enhanced
]
\textbf{Input}: The sender $\mathcal{P}_1$ holds a private set $X$, and the receiver $\mathcal{P}_2$ holds a private set $Y$.\\
\textbf{Output}: The receiver $\mathcal{P}_2$ outputs the union $X \cup Y$.\\
\textbf{Common}: The fixed PRF family $F^\mathsf{sso}$ and the ideal functionalities $\mathcal{F}_{\mathsf{ESSMQRPMT}}$ and $\mathcal{F}_{\mathsf{EQOTE}}$.
\begin{enumerate}[leftmargin=*, itemindent=0em,itemsep=0.0em]
\item $\mathcal{P}_1$ uniformly permutes $X$ and writes the result as $(x_1,\ldots,x_n)$.
\item $\mathcal{P}_2$ samples $k^\mathsf{sso}\leftarrow\{0,1\}^{4\kappa}$. The parties invoke $\mathcal{F}_{\mathsf{ESSMQRPMT}}$ on the permuted vector and $(Y,k^\mathsf{sso})$. They retain their Boolean shares of $E=([x_i\in Y])_{i\in[n]}$ and discard their SSOPRF shares.
\item The parties invoke $\mathcal{F}_{\mathsf{EQOTE}}$ with their shares of $E$ and $\mathcal{P}_1$'s message pairs $(x_i,\bot)$. Party $\mathcal{P}_2$ receives $(z_1,\ldots,z_n)$ and outputs $Y\cup\{z_i\mid z_i\ne\bot\}$.
\end{enumerate}
\end{tcolorbox}
\caption{Semi-honest PSU protocol preventing during-execution leakage.}
\label{semipsu}
\end{figure}

In the $(\mathcal{F}_{\mathsf{ESSMQRPMT}},\allowbreak\mathcal{F}_{\mathsf{EQOTE}})$-hybrid model, Figure~\ref{semipsu} securely realizes $\mathcal{F}_{\mathsf{PSU}}$ against static semi-honest adversaries. Either party's membership and SSOPRF shares are independent and uniform. These shares suffice to simulate the sender. Given $Y$ and the union $U$, the receiver's simulator places the elements of $U\setminus Y$ in uniformly chosen distinct positions in random order and fills the remaining positions with $\bot$. The sender's initial permutation gives exactly this distribution.

\section{Complexity Analysis}
\label{sec:complexity-analysis}

Let $|X|=|Y|=n$ and let $\ell$ be the item length. The two malicious-sender protocols have the following costs.

\noindent\textbf{Computation.} The outer OPRF~\cite{rr22,cm20} and the OPRF in indexed EQ each process $n$ inputs. SSOPRF uses APRR24's evaluator~\cite{aprr24} with two batched checks~\cite{abbk26}. The receiver evaluates both PRFs on its $n$ items and encodes the resulting pairs in $O(n)$ time~\cite{rr22,bpsy23}. The sender performs $n$ constant-cost decodings for fixed OKVS parameters. SSEQ uses $O(n\mathsf{out2})$ authenticated GMW gates. Including the $n$ transfers, each party uses $O(n(\mathsf{out2}+\kappa))$ symmetric operations for fixed item and PRF dimensions, with public-key operations confined to the base OTs.

\noindent\textbf{Communication.} Each OPRF batch costs $O(n\kappa)$ bits. In addition to its OT correlations, SSOPRF sends one binary and one ternary correction per query, authentication material, and two batch checks. Its cost is linear in $n$ for fixed PRF and security parameters. The OKVS takes $\epsilon n\mathsf{out2}$ bits. Indexed EQ sends $n$ additional OPRF values, while SSEQ costs $O(n\mathsf{out2}\kappa)$ bits. OTE and EQOTE transfer $n$ tuples of $\ell+\mathsf{out1}+\mathsf{out2}$ bits. Both protocols therefore use $O(n(\mathsf{out2}\kappa+\kappa+\ell+\mathsf{out1}))$ bits, linear in $n$ for fixed lengths and security parameters.

\noindent\textbf{Rounds.} Let $r_\Pi$ denote the number of communication rounds of $\Pi$. The OKVS transmission takes one round between SSOPRF and equality testing. Thus $r_{\mathsf{EMQRPMT}}=r_{\mathsf{SSOPRF}}+1+r_{\mathsf{EQ}}$ and $r_{\mathsf{ESSMQRPMT}}=r_{\mathsf{SSOPRF}}+1+r_{\mathsf{SSEQ}}$. The PSU protocols take
\begin{align*}
r_{\mathsf{malPSU}} &= r_{\mathsf{OPRF}}+r_{\mathsf{EMQRPMT}}+r_{\mathsf{OTE}},\\
r_{\mathsf{malPSU\mbox{-}dl}} &= r_{\mathsf{OPRF}}+r_{\mathsf{ESSMQRPMT}}+r_{\mathsf{EQOTE}},\\
r_{\mathsf{semiPSU}} &= r_{\mathsf{ESSMQRPMT}}+r_{\mathsf{EQOTE}}.
\end{align*}
Indexed EQ adds one message to the constant-round OPRF. SSEQ uses a GMW equality tree of depth $\lceil\log_2\mathsf{out2}\rceil$. Figure~\ref{malpsu} thus takes a constant number of rounds, and the secret-shared variants take $O(\log\mathsf{out2})$ rounds, independent of $n$.

\section{Extending MQRPMT to Private Set Operations (PSO)}
\label{secpso}

Figure~\ref{pso} uses ESSMQRPMT for the four set operations of CZZ$^{+}$24~\cite{czz24}, with outputs specified in Figure~\ref{figpsi_variants}. For Card-secret-sharing, $\mathcal{F}_{\mathsf{HW}}$ takes the parties' Boolean shares of $E$ and gives only its Hamming weight to $\mathcal{P}_2$. A linear-size GMW circuit implements this step in the semi-honest model.

\begin{figure}[htb]
\centering
\begin{tcolorbox}[
    colback=white,
    colframe=black,
    arc=0mm,
    boxrule=0.5pt,
    left=6pt,
    right=6pt,
    top=4pt,
    bottom=4pt,
    sharp corners,
    width=\linewidth,
    enhanced
]
    \noindent\textsc{Inputs.} $\mathcal{P}_1$ holds $X=\{x_1,\ldots,x_n\}$ with associated values $(v_i)_{i\in[n]}$, and $\mathcal{P}_2$ holds an $n$-element set $Y$. Both sets contain $\ell$-bit items. Let $h=|X\cap Y|$.

    \noindent\textbf{PSI and PSI-CA.} Give $\mathcal{P}_2$ the intersection $X\cap Y$ for PSI, or $h$ for PSI-CA.

    \noindent\textbf{Card-sum.} Give $h$ to both parties and $\sum_{i:x_i\in Y}v_i$ to $\mathcal{P}_1$.

    \noindent\textbf{Card-secret-sharing.} Give the parties random XOR shares of $(z_i)_{i\in[n]}$, where $z_i=x_i$ if $x_i\in Y$ and $z_i=0^\ell$ otherwise. Also give $h$ to $\mathcal{P}_2$.
\end{tcolorbox}
\caption{Ideal functionality $\mathcal{F}_{\mathsf{PSO}}$ for PSO beyond PSU.}
\label{figpsi_variants}
\end{figure}

\begin{figure*}[htb]
\centering
\begin{tcolorbox}[
    colback=white,
    colframe=gray!60,
    arc=0mm,
    boxrule=0.5pt,
    left=10pt,
    right=10pt,
    top=8pt,
    bottom=8pt,
    sharp corners,
    width=\linewidth,
    enhanced
]
\textbf{Input}: The sender $\mathcal{P}_1$ holds a private set $X=\{x_1,\ldots,x_n\}$ together with an associated value set $V=\{v_1,\ldots,v_n\}$, and the receiver $\mathcal{P}_2$ holds a private set $Y=\{y_1,\ldots,y_n\}$, where $x_i,y_i\in\{0,1\}^{\ell}$ and $v_i\in\mathbb{Z}_p$. Let $q$ be a sufficiently large integer such that $q \gg n\cdot p$.\\
\textbf{Common}: The fixed PRF family $F^\mathsf{sso}$ and the ideal functionalities $\mathcal{F}_{\mathsf{ESSMQRPMT}}$, $\mathcal{F}_{\mathsf{OTE}}$, $\mathcal{F}_{\mathsf{EQOTE}}$, and $\mathcal{F}_{\mathsf{HW}}$.

\textbf{PSI, PSI-CA, and Card-sum}:
\begin{enumerate}[leftmargin=*, itemindent=0em,itemsep=0.0em]
\item Party $\mathcal{P}_1$ samples $\pi\leftarrow S_n$ and sets $\widetilde{x}_i=x_{\pi(i)}$ for every $i\in[n]$. For Card-sum, it also sets $\widetilde{v}_i=v_{\pi(i)}$. The parties use this order throughout the selected protocol.
\item Party $\mathcal{P}_2$ samples $k^\mathsf{sso}\leftarrow\{0,1\}^{4\kappa}$. The parties invoke $\mathcal{F}_{\mathsf{ESSMQRPMT}}$ with inputs $\widetilde{X}=(\widetilde{x}_1,\ldots,\widetilde{x}_n)$ and $(Y,k^\mathsf{sso})$, respectively, and discard the SSOPRF shares. Party $\mathcal{P}_1$ sends $\langle E\rangle_1$ to $\mathcal{P}_2$, which reconstructs $E=\langle E\rangle_1\oplus\langle E\rangle_2$. Thus, $e_i=1$ if and only if $\widetilde{x}_i\in Y$.
\item Execute the selected variant:
\begin{itemize}[leftmargin=*, itemindent=0em,itemsep=0.0em]
  \item \textbf{PSI-CA}: $\mathcal{P}_2$ outputs the Hamming weight of $E$, which equals $|X \cap Y|$.
  \item \textbf{PSI}: The parties invoke $\mathcal{F}_{\mathsf{OTE}}$ with $\mathcal{P}_1$ holding the ordered batch $\{(\bot,\widetilde{x}_i)\}_{i\in[n]}$ and $\mathcal{P}_2$ holding $E$. Party $\mathcal{P}_2$ receives $Z=(z_1,\ldots,z_n)$ and outputs $\{z_i\mid z_i\ne\bot\}=X\cap Y$.
  \item \textbf{Card-sum}: Party $\mathcal{P}_1$ samples $r_i\in\mathbb{Z}_q$ and sets $r'=\sum_{i=1}^{n}r_i\bmod q$. The parties invoke $\mathcal{F}_{\mathsf{OTE}}$ with $\mathcal{P}_1$ holding $\{(r_i,r_i+\widetilde{v}_i)\}_{i=1}^{n}$ and $\mathcal{P}_2$ holding $E$. Party $\mathcal{P}_2$ obtains $S'=\sum_{i=1}^{n}(r_i+e_i\widetilde{v}_i)\bmod q$, outputs the Hamming weight of $E$, and sends both values to $\mathcal{P}_1$. Party $\mathcal{P}_1$ outputs the Hamming weight and $S=(S'-r')\bmod q$.
\end{itemize}
\end{enumerate}

\textbf{Card-secret-sharing}:
\begin{enumerate}[leftmargin=*, itemindent=0em,itemsep=0.0em]
\item Party $\mathcal{P}_2$ samples $k^\mathsf{sso}\leftarrow\{0,1\}^{4\kappa}$. The parties invoke $\mathcal{F}_{\mathsf{ESSMQRPMT}}$ on the original order $X=(x_1,\ldots,x_n)$ and $(Y,k^\mathsf{sso})$. They receive Boolean shares $\langle E\rangle_1$ and $\langle E\rangle_2$ and discard the SSOPRF shares.
\item Party $\mathcal{P}_1$ samples $r_i\in\{0,1\}^{\ell}$ and invokes $\mathcal{F}_{\mathsf{EQOTE}}$ with the ordered batch $\{(r_i,r_i\oplus x_i)\}_{i=1}^{n}$ and $\langle E\rangle_1$, while $\mathcal{P}_2$ inputs $\langle E\rangle_2$. Party $\mathcal{P}_2$ receives $Z=(z_1,\ldots,z_n)$.
\item The parties invoke $\mathcal{F}_{\mathsf{HW}}$ on $\langle E\rangle_1$ and $\langle E\rangle_2$. Party $\mathcal{P}_1$ outputs $\langle Z\rangle_1=(r_1,\ldots,r_n)$, and $\mathcal{P}_2$ outputs $|X\cap Y|$ and $\langle Z\rangle_2=Z$.
\end{enumerate}
\end{tcolorbox}
\caption{PSO protocols from ESSMQRPMT beyond PSU.}
\label{pso}
\end{figure*}

In the semi-honest model with the ideal calls listed in Figure~\ref{pso}, the four protocols realize $\mathcal{F}_{\mathsf{PSO}}$. For PSI, PSI-CA, and Card-sum, the secret permutation makes the opened vector uniform among vectors of weight $h=|X\cap Y|$. The receiver's simulator sets the sender's opening to the XOR of this vector and a fresh receiver share. For PSI it places the intersection items at the one-positions in random order. For Card-sum the receiver's transfers are independently masked, and the sender's simulator obtains the returned sum by adding its masks to the ideal sum modulo $q$. For Card-secret-sharing the uniform masks give each party its prescribed share in the original order, and $\mathcal{F}_{\mathsf{HW}}$ reveals only $h$ to the receiver.

\begin{table}[htb]
\centering
\caption{Performance comparison between CZZ$^+$24 \cite{czz24} and our PSI-CA under different network settings. Values in parentheses show ratios relative to CZZ$^+$24, where \textbf{\color{poscolor}blue} indicates speedups and {\color{negcolor}red} indicates increased overhead.}
\label{tab:czz-vs-psica}
\setlength{\tabcolsep}{4pt}
\resizebox{\columnwidth}{!}{
\begin{NiceTabular}{ll ccc c}[
  code-before = {
    \rowcolor{headerblue}{1,2}
    \rowcolors{3}{white}{rowgray}
  }
]
\toprule
\Block{2-1}{\textcolor{white}{\textbf{Size ($n$)}}} & \Block{2-1}{\textcolor{white}{\textbf{Protocol}}} & \Block{1-3}{\textcolor{white}{\textbf{Time (s)}}} & & & \Block{2-1}{\textcolor{white}{\textbf{Com (MB)}}} \\
\cmidrule(lr){3-5}
& & \textcolor{white}{\textbf{LAN}} & \textcolor{white}{\textbf{WAN (200)}} & \textcolor{white}{\textbf{WAN (100)}} & \\
\midrule
\Block{2-1}{$2^{12}$}
& CZZ$^+$24 \cite{czz24} & 0.30 & 0.42 & 0.37 & 0.03 \\
& PSI-CA & \Block{}{0.027\\(\textbf{\color{poscolor}11.31$\times$})} & \Block{}{0.698\\({\color{negcolor}0.60$\times$})} & \Block{}{0.762\\({\color{negcolor}0.49$\times$})} & \Block{}{1.544\\({\color{negcolor}0.02$\times$})} \\
\midrule
\Block{2-1}{$2^{16}$}
& CZZ$^+$24 \cite{czz24} & 4.35 & 4.63 & 4.68 & 4.45 \\
& PSI-CA & \Block{}{0.150\\(\textbf{\color{poscolor}29.00$\times$})} & \Block{}{1.798\\(\textbf{\color{poscolor}2.57$\times$})} & \Block{}{2.567\\(\textbf{\color{poscolor}1.82$\times$})} & \Block{}{19.618\\({\color{negcolor}0.23$\times$})} \\
\midrule
\Block{2-1}{$2^{20}$}
& CZZ$^+$24 \cite{czz24} & 69.10 & 72.11 & 74.86 & 71.20 \\
& PSI-CA & \Block{}{2.290\\(\textbf{\color{poscolor}30.18$\times$})} & \Block{}{15.397\\(\textbf{\color{poscolor}4.68$\times$})} & \Block{}{27.776\\(\textbf{\color{poscolor}2.70$\times$})} & \Block{}{307.042\\({\color{negcolor}0.23$\times$})} \\
\bottomrule
\end{NiceTabular}
}
\end{table}

\begin{table}[htb]
\centering
\caption{Performance comparison between CZZ$^+$24 \cite{czz24} and our PSI under different network settings. Values in parentheses show ratios relative to CZZ$^+$24, where \textbf{\color{poscolor}blue} indicates speedups and {\color{negcolor}red} indicates increased overhead.}
\label{tab:czz-vs-psi-updated}
\setlength{\tabcolsep}{4pt}
\resizebox{\columnwidth}{!}{
\begin{NiceTabular}{ll ccc c}[
  code-before = {
    \rowcolor{headerblue}{1,2}
    \rowcolors{3}{white}{rowgray}
  }
]
\toprule
\Block{2-1}{\textcolor{white}{\textbf{Size ($n$)}}} & \Block{2-1}{\textcolor{white}{\textbf{Protocol}}} & \Block{1-3}{\textcolor{white}{\textbf{Time (s)}}} & & & \Block{2-1}{\textcolor{white}{\textbf{Com (MB)}}} \\
\cmidrule(lr){3-5}
& & \textcolor{white}{\textbf{LAN}} & \textcolor{white}{\textbf{WAN (200)}} & \textcolor{white}{\textbf{WAN (100)}} & \\
\midrule
\Block{2-1}{$2^{12}$}
& CZZ$^+$24 \cite{czz24} & 0.42 & 0.47 & 0.50 & 0.18 \\
& PSI & \Block{}{0.039\\(\textbf{\color{poscolor}10.70$\times$})} & \Block{}{0.828\\({\color{negcolor}0.57$\times$})} & \Block{}{0.887\\({\color{negcolor}0.56$\times$})} & \Block{}{1.709\\({\color{negcolor}0.11$\times$})} \\
\midrule
\Block{2-1}{$2^{16}$}
& CZZ$^+$24 \cite{czz24} & 4.61 & 4.77 & 4.49 & 6.48 \\
& PSI & \Block{}{0.170\\(\textbf{\color{poscolor}27.11$\times$})} & \Block{}{1.993\\(\textbf{\color{poscolor}2.39$\times$})} & \Block{}{2.881\\(\textbf{\color{poscolor}1.56$\times$})} & \Block{}{22.127\\({\color{negcolor}0.29$\times$})} \\
\midrule
\Block{2-1}{$2^{20}$}
& CZZ$^+$24 \cite{czz24} & 71.05 & 74.62 & 78.35 & 103.23 \\
& PSI & \Block{}{2.463\\(\textbf{\color{poscolor}28.84$\times$})} & \Block{}{17.910\\(\textbf{\color{poscolor}4.17$\times$})} & \Block{}{32.120\\(\textbf{\color{poscolor}2.44$\times$})} & \Block{}{347.051\\({\color{negcolor}0.30$\times$})} \\
\bottomrule
\end{NiceTabular}
}
\end{table}

\begin{table}[htb]
\centering
\caption{Performance comparison between CZZ$^+$24 \cite{czz24} and our Card-sum under different network settings. Values in parentheses show ratios relative to CZZ$^+$24, where \textbf{\color{poscolor}blue} indicates speedups and {\color{negcolor}red} indicates increased overhead.}
\label{tab:czz-vs-cardsum}
\setlength{\tabcolsep}{4pt}
\resizebox{\columnwidth}{!}{
\begin{NiceTabular}{ll ccc c}[
  code-before = {
    \rowcolor{headerblue}{1,2}
    \rowcolors{3}{white}{rowgray}
  }
]
\toprule
\Block{2-1}{\textcolor{white}{\textbf{Size ($n$)}}} & \Block{2-1}{\textcolor{white}{\textbf{Protocol}}} & \Block{1-3}{\textcolor{white}{\textbf{Time (s)}}} & & & \Block{2-1}{\textcolor{white}{\textbf{Com (MB)}}} \\
\cmidrule(lr){3-5}
& & \textcolor{white}{\textbf{LAN}} & \textcolor{white}{\textbf{WAN (200)}} & \textcolor{white}{\textbf{WAN (100)}} & \\
\midrule
\Block{2-1}{$2^{12}$}
& CZZ$^+$24 \cite{czz24} & 0.568 & 0.571 & 0.587 & 0.153 \\
& Card-sum & \Block{}{0.039\\(\textbf{\color{poscolor}14.46$\times$})} & \Block{}{0.850\\({\color{negcolor}0.67$\times$})} & \Block{}{0.903\\({\color{negcolor}0.65$\times$})} & \Block{}{1.709\\({\color{negcolor}0.09$\times$})} \\
\midrule
\Block{2-1}{$2^{16}$}
& CZZ$^+$24 \cite{czz24} & 4.879 & 5.051 & 5.161 & 5.981 \\
& Card-sum & \Block{}{0.202\\(\textbf{\color{poscolor}24.12$\times$})} & \Block{}{2.048\\(\textbf{\color{poscolor}2.47$\times$})} & \Block{}{2.937\\(\textbf{\color{poscolor}1.76$\times$})} & \Block{}{22.127\\({\color{negcolor}0.27$\times$})} \\
\midrule
\Block{2-1}{$2^{20}$}
& CZZ$^+$24 \cite{czz24} & 74.461 & 77.560 & 80.983 & 95.231 \\
& Card-sum & \Block{}{2.998\\(\textbf{\color{poscolor}24.84$\times$})} & \Block{}{18.547\\(\textbf{\color{poscolor}4.18$\times$})} & \Block{}{32.802\\(\textbf{\color{poscolor}2.47$\times$})} & \Block{}{347.051\\({\color{negcolor}0.27$\times$})} \\
\bottomrule
\end{NiceTabular}
}
\end{table}

\begin{table}[htb]
\centering
\caption{Performance evaluation of our Card-secret-sharing protocol under various network settings.}
\label{tab:card-secret-sharing}

\resizebox{\columnwidth}{!}{
\begin{NiceTabular}{l c ccc c}[
  code-before = {
    \rowcolor{headerblue}{1,2}
    \rowcolors{3}{white}{rowgray}
  }
]
\toprule

\Block{2-1}{\textcolor{white}{\textbf{Protocol}}} & \Block{2-1}{\textcolor{white}{\textbf{Size ($n$)}}} & \multicolumn{3}{c}{\textcolor{white}{\textbf{Time (s)}}} & \Block{2-1}{\textcolor{white}{\textbf{Com (MB)}}} \\
\cmidrule(lr){3-5}

& & \textcolor{white}{\textbf{LAN}} & \textcolor{white}{\textbf{WAN (200)}} & \textcolor{white}{\textbf{WAN (100)}} & \\
\midrule

\Block{3-1}{Card-secret-\\sharing} 
& $2^{12}$ & 0.039 & 0.834 & 0.893 & 1.709 \\
& $2^{16}$ & 0.201 & 2.033 & 2.918 & 22.127 \\
& $2^{20}$ & 2.957 & 18.407 & 32.702 & 347.051 \\
\bottomrule
\end{NiceTabular}
}
\end{table}

\noindent \textbf{Computation--communication trade-off}. Our PSO variants communicate more than CZZ$^+$24. They are already faster in LAN at $n=2^{12}$, while CZZ$^+$24 remains faster in the two WAN settings at this size. From $n=2^{16}$ onward, all measured LAN and WAN running times favor our variants.

\noindent \textbf{PSI and PSI-CA}. At $n=2^{20}$ in LAN, PSI-CA and PSI are $30.18\times$ and $28.84\times$ faster than CZZ$^+$24, respectively (Tables~\ref{tab:czz-vs-psica} and~\ref{tab:czz-vs-psi-updated}). Their speedups at $100$ Mbps are $2.70\times$ and $2.44\times$.

\noindent\textbf{Card-sum}. At $n=2^{20}$, Card-sum is $24.84\times$ faster in LAN and $4.18\times$ and $2.47\times$ faster in the $200$ Mbps and $100$ Mbps WAN settings, respectively (Table~\ref{tab:czz-vs-cardsum}).

\noindent\textbf{Card-secret-sharing}. CZZ$^+$24~\cite{czz24} provides no implementation of this variant, so Table~\ref{tab:card-secret-sharing} reports absolute measurements. At $n=2^{20}$, the protocol takes $2.957$ seconds in LAN and communicates $347.051$ MB. Its running time is $18.407$ seconds at $200$ Mbps and $32.702$ seconds at $100$ Mbps.

\section{SSOPRF Protocol and Security}
\label{secssoprf}

The query holder $\mathcal{P}_1$ and the key holder $\mathcal{P}_2$ evaluate the strong alternating-moduli PRF of APRR24~\cite{aprr24}, $F^\mathsf{sso}(k,x)=B\mu\bigl(A(G(x\|1)\odot k)\bigr)$. Here $G$ and $B$ are public binary linear maps, $A\in\mathbb{F}_3^{\phi\times t}$, $t=4\kappa$, $\phi=256$, and $\mu:\mathbb{F}_3\to\mathbb{F}_2$ acts coordinate-wise. All queries use the same key and independent preprocessing. Two one-sided authentication checks based on ABHNS26~\cite{abbk26} bind each query to its output shares before $\mathcal{P}_2$ sends the OKVS.

\noindent\textbf{Input correction.} For each $i$, preprocessing samples a uniform query-length string $\omega_i$ and sets $h_i=G(\omega_i\|1)$. It gives $\mathcal{P}_1$ the authenticated pair $(\omega_i,a_i)$ and $\mathcal{P}_2$ a share $b_i$ such that $a_i+b_i=h_i\odot k$ over $\mathbb{F}_3$. In APRR24's role-reversed OTs, $\mathcal{P}_1$ supplies $-a_{i,j}$ and $h_{i,j}-a_{i,j}$ and $\mathcal{P}_2$ chooses with $k_j$. The first batch check verifies that the OT messages agree with the authenticated values and that $h_i=G(\omega_i\|1)$. Party $\mathcal{P}_1$ sends $\delta_i=x_i\oplus\omega_i$, fixing the effective query $x_i^{\prime\prime}=\omega_i\oplus\delta_i$. With $g_i=G(\delta_i\|0)$, the parties compute
\begin{align*}
a_i'&=(1-2g_i)\odot a_i,\\
b_i'&=(1-2g_i)\odot b_i+g_i\odot k.
\end{align*}
The update preserves authentication and gives $a_i'+b_i'=(h_i\oplus g_i)\odot k=G(x_i^{\prime\prime}\|1)\odot k$.

\noindent\textbf{Modulus conversion.} The parties compute $u_{1,i}=Aa_i'$ and $u_{2,i}=Ab_i'$ locally. Preprocessing binds an independent authenticated choice $\rho_i\in\mathbb{F}_3^\phi$ to $\mathcal{P}_1$'s random one-out-of-three OTs. Party $\mathcal{P}_1$ opens $\eta_i=u_{1,i}-\rho_i$. After the batch check, $\mathcal{P}_2$ rotates each OT table so that choice $\rho_i$ selects the entry for $\rho_i+\eta_i=u_{1,i}$. The OT output shares satisfy $v_{1,i}\oplus v_{2,i}=\mu(u_{1,i}+u_{2,i})$. Each party outputs $s_{j,i}=Bv_{j,i}$, so $s_{1,i}\oplus s_{2,i}=F^\mathsf{sso}(k,x_i^{\prime\prime})$.

\noindent\textbf{Security.} Assuming actively secure OT or vector oblivious linear evaluation for the two authenticated correlations and negligible soundness error in the batch checks, this protocol securely realizes $\mathcal{F}_{\mathsf{SSOPRF}}$ with abort against a static malicious query holder or a static semi-honest key holder. For a malicious $\mathcal{P}_1$, the simulator extracts $(\omega_i,a_i)$ from preprocessing and submits the ordered queries $\omega_i\oplus\delta_i$ to the functionality. The second check binds the OT choice to $Aa_i'$. Given each ideal share $s_{1,i}$, the simulator samples $v_{1,i}$ uniformly subject to $Bv_{1,i}=s_{1,i}$ and programs the ternary OT tables accordingly. The fresh OT masks and full row rank of $B$ give this distribution even for repeated queries. The correlation simulators generate the remaining messages and pass on any abort. For a semi-honest $\mathcal{P}_2$, $\omega_i$ and $\rho_i$ mask the two corrections, so the APRR24 simulation applies.

\section{EQ and SSEQ Protocols and Security}
\label{seceq}

\noindent\textbf{Indexed EQ.} At position $i$, let $\alpha_i=H_{\mathsf{in}}(\operatorname{enc}(i)\|a_i)$ and $\beta_i=H_{\mathsf{in}}(\operatorname{enc}(i)\|b_i)$. The comparison values, encodings, and OPRF outputs are all 128 bits in our instantiation. Using a fresh key $K_{\mathsf{eq}}$ from $\mathcal{P}_2$, the batched OPRF gives $u_i=F^{\mathsf{eq}}_{K_{\mathsf{eq}}}(\alpha_i)$ to $\mathcal{P}_1$. Party $\mathcal{P}_1$ sends the vector $(u_i)_{i\in[n]}$ to $\mathcal{P}_2$, which sets $e_i=[u_i=F^{\mathsf{eq}}_{K_{\mathsf{eq}}}(\beta_i)]$. Only $\mathcal{P}_2$ receives the result.

In the random-oracle model with ideal OPRF, indexed EQ securely realizes $\mathcal{F}_{\mathsf{EQ}}$ against a static malicious $\mathcal{P}_1$ or a static semi-honest $\mathcal{P}_2$. For a semi-honest $\mathcal{P}_2$, the simulator calls $\mathsf{Test}_i(a)$ on each query $H_{\mathsf{in}}(\operatorname{enc}(i)\|a)$. It computes $u_i$ at the encoding of a matching query if one exists. Otherwise it computes $u_i$ at a fresh random encoding and assigns that encoding to the first matching query. All other distinct inputs receive independent random encodings.

For a malicious $\mathcal{P}_1$, the simulator submits an $a_i$ whose recorded indexed hash query has OPRF value $u_i$, or $\perp$ if there is none. The index binds each such query to its slot. An unassociated value can match only by guessing the receiver's OPRF value or through a collision. For honest unequal inputs, the probability of any false match is at most $\operatorname{poly}(n)2^{-128}+\operatorname{negl}(\kappa)$.

\noindent\textbf{SSEQ.} One-sided authenticated GMW~\cite{nnob12} realizes $\mathcal{F}_{\mathsf{SSEQ}}$ with abort against the same corruptions by comparing each $\mathsf{out2}$-bit pair $(a_i,b_i)$ and returning fresh Boolean shares of $[a_i=b_i]$ in input order. The GMW simulator extracts $\mathcal{P}_1$'s effective inputs on the authenticated wires. For $\mathcal{P}_2$, it simulates the circuit view from the receiver's input and output share.

\section{PRF Output Lengths}
\label{lengthset}

The $n$ outer OPRF queries, $n$ receiver items, and two plaintext candidates per transfer give at most $4n$ inputs to $F^\mathsf{o}$. There are at most $2n$ guesses of an unqueried outer tag and at most $3n$ guesses of a hidden SSOPRF value or difference, one per comparison and one per transfer branch. Including outer-tag collisions and OKVS failure gives
\begin{equation*}
\begin{aligned}
\epsilon_{\mathsf{tot}}\le{}&2^{-\lambda}
+\frac{(4n)(4n-1)}{2^{\mathsf{out1}+1}}\\
&+2n\,2^{-\mathsf{out1}}+3n\,2^{-\mathsf{out2}}\\
&+\operatorname{poly}(n)2^{-\kappa}+\operatorname{negl}(\kappa).
\end{aligned}
\end{equation*}
The last two terms account for authentication failures, indexed EQ guesses and collisions, and the distinguishing advantages of the PRFs and subprotocols. The full-row-rank matrix $B$ in SSOPRF requires $\mathsf{out2}\le\phi=256$.

For $n=2^{20}$, $\lambda=40$, and $\kappa=\mathsf{out1}=\mathsf{out2}=128$, the collision term is below $2^{-85}$, the outer-tag guessing term is $2^{-107}$, and the SSOPRF guessing term is below $2^{-106}$. The $2^{-40}$ OKVS term dominates these explicit bounds.

\section{PSU Security}
\label{proofpsusec}

Assume secure PRFs and a secure OKVS. Both protocols use ideal OPRF and SSOPRF. Figure~\ref{malpsu} also uses ideal EQ and OTE, and Figure~\ref{malpsu1} uses ideal SSEQ and EQOTE.

\begin{theorem}
\label{proofpsu}
In these hybrid models, the protocols in Figures~\ref{malpsu} and~\ref{malpsu1} securely realize $\mathcal{F}_{\mathsf{PSU}}$ with abort against a static malicious sender or a static semi-honest receiver.
\end{theorem}

\begin{proof}
\emph{Malicious sender.} The simulator answers the outer OPRF queries under a fresh key $k^\mathsf{o}$, records the effective SSOPRF query $x_i^{\prime\prime}$ at each position, and generates the sender's shares $s_{1,i}$ and the OKVS as in Appendix~\ref{app:ssmqrpmt}. It sees both transfer branches. For OTE, set $d_i=0$. For EQOTE, the simulator knows both the Boolean share $\langle e_i\rangle_1$ it gave the sender and the share $\langle e_i\rangle_1'$ the sender supplies to EQOTE. Set $d_i=\langle e_i\rangle_1\oplus\langle e_i\rangle_1'$. In either protocol the receiver obtains branch $e_i\oplus d_i$, where $e_i$ is the equality bit on the effective comparison inputs.

The simulator takes at most one item per slot. It adds $z$ to $X_{\mathsf{eff}}$ if $m_{i,d_i}$ parses as $z\|z'\|z''$ and
\[
F^\mathsf{o}(k^\mathsf{o},z)=z'=x_i^{\prime\prime}
\quad\text{and}\quad z''=s_{1,i}.
\]
The simulator forwards any abort and otherwise submits $X_{\mathsf{eff}}$ to $\mathcal{F}_{\mathsf{PSU}}$. It can apply this rule without $Y$.

Consider a tuple accepted by the receiver. The outer check gives $z'=F^\mathsf{o}(k^\mathsf{o},z)$. Substituting the receiver's SSOPRF share into the second check gives
\begin{align*}
z''\oplus s_{1,i}
&=F^\mathsf{sso}(k^\mathsf{sso},x_i^{\prime\prime})
  \oplus F^\mathsf{sso}(k^\mathsf{sso},z').
\end{align*}
For distinct tags, if either lies outside the receiver's tag set $Y'$, the sender must guess this difference. In the random-function hybrid, the value at that tag is uniform even given the other value, the OKVS, and the sender's shares. Outside the errors bounded in Appendix~\ref{lengthset}, a nonmember query $x_i^{\prime\prime}\notin Y'$ therefore requires $z'=x_i^{\prime\prime}$ and $z''=s_{1,i}$. Its equality bit is zero by Appendix~\ref{app:ssmqrpmt}, so the receiver selects $m_{i,d_i}$ and its checks agree with extraction. If $x_i^{\prime\prime}\in Y'$, either branch may be selected, but every accepted tag lies in $Y'$. Outside an outer-tag collision, its plaintext is already in $Y$, as is any item extracted at this slot. Hence $Y\cup Z^*=Y\cup X_{\mathsf{eff}}$ except with error at most $\epsilon_{\mathsf{tot}}$.

\emph{Semi-honest receiver.} Given $Y$ and the ideal union $U$, the simulator places the elements of $D=U\setminus Y$ at uniformly chosen distinct positions in random order, as in the sender's permutation. It runs the receiver's code to generate its keys and OKVS $P$, and samples independent uniform SSOPRF shares $s_{2,i}$. For a position assigned $x\in D$, it prepares the tuple $x\|x'\|s_{1,i}$, where $x'=F^\mathsf{o}(k^\mathsf{o},x)$ and $s_{1,i}=F^\mathsf{sso}(k^\mathsf{sso},x')\oplus s_{2,i}$. It sets the remaining transfer outputs to $\bot$.

For EQ, the simulator returns the membership vector with zeros at the positions of $D$ and answers every offline test $\mathsf{Test}_i(a)=[a=q_{i,1}]$. At a position assigned $x\in D$, it computes $q_{i,1}=s_{1,i}\oplus\mathsf{Decode}(P,x')$. At every member position, OKVS correctness gives $q_{i,1}=s_{2,i}$ regardless of which member occupies that position. For SSEQ it returns independent uniform Boolean shares. The simulator delivers the prepared tuples at the final transfer. The resulting view has the real distribution outside the same error events.
\end{proof}

With the SSOPRF and equality protocols of Appendices~\ref{secssoprf} and~\ref{seceq} and secure OPRF and transfer protocols for the stated corruptions, sequential composition adds the subprotocol advantages to $\epsilon_{\mathsf{tot}}$.

\section{EMQRPMT and ESSMQRPMT Performance}
\label{evamqrpmt}

Table~\ref{tab:mqrpmt-comparison} reports the isolated cost of EMQRPMT and ESSMQRPMT.

\begin{table}[htbp]
\centering
\caption{Performance of EMQRPMT and ESSMQRPMT under different network settings.}
\label{tab:mqrpmt-comparison}

\resizebox{\columnwidth}{!}{
\begin{NiceTabular}{l c ccc c}[
  code-before = {
    \rowcolor{headerblue}{1,2}
    \rowcolors{3}{white}{rowgray}
  }
]
\toprule
\Block{2-1}{\textcolor{white}{\textbf{Protocol}}} & \Block{2-1}{\textcolor{white}{\textbf{Input Size}}} & \multicolumn{3}{c}{\textcolor{white}{\textbf{Time (s)}}} & \Block{2-1}{\textcolor{white}{\textbf{Com (MB)}}} \\
\cmidrule(lr){3-5}

& & \textcolor{white}{\textbf{LAN}} & \textcolor{white}{\textbf{WAN (200)}} & \textcolor{white}{\textbf{WAN (100)}} & \\
\midrule

\Block{5-1}{EMQRPMT (Fig. \ref{mqrpmt})} 
& $2^{12}$ & 0.10 & 1.11 & 1.21 & 2.67 \\
& $2^{14}$ & 0.22 & 1.50 & 1.83 & 7.94 \\
& $2^{16}$ & 0.71 & 3.08 & 4.23 & 28.96 \\
& $2^{18}$ & 2.71 & 8.47 & 12.95 & 112.64 \\
& $2^{20}$ & 10.69 & 29.98 & 48.13 & 447.64 \\
\midrule

\Block{5-1}{ESSMQRPMT (Fig. \ref{ssmqrpmt})} 
& $2^{12}$ & 0.24 & 1.56 & 1.67 & 2.60 \\
& $2^{14}$ & 0.79 & 2.48 & 2.81 & 8.12 \\
& $2^{16}$ & 2.67 & 5.95 & 7.15 & 29.99 \\
& $2^{18}$ & 9.53 & 19.33 & 24.09 & 117.08 \\
& $2^{20}$ & 37.80 & 73.01 & 92.35 & 465.76 \\
\bottomrule
\end{NiceTabular}
}
\end{table}

Across the tested sizes, both protocols scale approximately linearly. At $n=2^{20}$, EMQRPMT and ESSMQRPMT take $10.69$ and $37.80$ seconds in LAN, communicate $447.64$ and $465.76$ MB, and take $48.13$ and $92.35$ seconds at $100$ Mbps, respectively. ESSMQRPMT uses authenticated GMW equality to retain secret-shared outputs, which accounts for its higher running time and the corresponding difference between the primary protocol in Figure~\ref{malpsu} and the leakage-resistant variant in Figure~\ref{malpsu1}.

\end{document}